\pdfoutput=1
\documentclass[10pt,twocolumn]{article}

\usepackage[utf8]{inputenc}
\usepackage[T1]{fontenc}
\usepackage[margin=0.72in,columnsep=0.22in]{geometry}
\usepackage{mathptmx}
\usepackage{amsmath,amssymb,amsfonts}
\usepackage{graphicx}
\usepackage{booktabs}
\usepackage{multirow}
\usepackage{array}
\usepackage{xcolor}
\usepackage{microtype}
\usepackage{placeins}
\usepackage{url}
\usepackage[numbers,sort&compress]{natbib}
\usepackage[hidelinks]{hyperref}
\begin{document}

\twocolumn[
\begin{@twocolumnfalse}
\begin{center}
  {\Large\bfseries Pixel-Space Flow Matching for Optical Inverse Problems:\\[2pt]
  Dehazing and PSF-Guided Fluorescence Restoration\par}
  \vspace{0.8em}
  {\normalsize Sebasti\'an Salazar-Colores$^{*}$\par}
  \vspace{0.3em}
  {\small\itshape Artificial Intelligence Laboratory (LabENDIA), Centro de Investigaciones en \'Optica, A.C.\ (CIO),\\
  Loma del Bosque 115, Col.\ Lomas del Campestre, 37150 Le\'on, Guanajuato, M\'exico\par}
  \vspace{0.3em}
  {\small $^{*}$Corresponding author: \texttt{sebastian.salazar@cio.mx} \;\textbullet\; ORCID: \href{https://orcid.org/0000-0002-6353-0864}{0000-0002-6353-0864} \;\textbullet\; Preprint (December 2026)\par}
\end{center}
\vspace{0.4em}
\hrule
\vspace{0.6em}
\noindent\textbf{Abstract.} Restoring images directly in pixel space avoids frozen autoencoder bottlenecks and allows a known optical forward operator to be applied at each sampling step. We evaluate pixel-space flow-matching Transformers against frozen-VAE latent diffusion and deterministic baselines in atmospheric dehazing (direct restoration) and fluorescence microscopy (with per-step Fourier data consistency). Across four real-camera fog datasets, 4-step pixel-space flow matching improved 3-seed average PSNR by $0.36\,$dB over an identical deterministic network, while a classical dark-channel prior achieved the highest average PSNR. At $1600{\times}1200$ pixels, the tiled transformer ran $16.5$ times faster than ResShift on the same GPU with matched precision and tile batching. In microscopy with simulated blur on experimental confocal images, a network trained on Gaussian blur incorporated a simulated circular-pupil diffraction operator at inference without retraining. Interleaving Fourier updates at each step increased Canny edge overlap (Edge-F1) and lowered out-of-band spectral power error relative to a single final projection, but degraded PSNR, SSIM, and LPIPS while Fourier ring correlation remained near zero beyond the cutoff (and broadband confocal shot noise confounded Edge-F1).

\vspace{0.45em}
\vspace{0.6em}
\hrule
\vspace{1.1em}
\end{@twocolumnfalse}
]

\section{Introduction}
\label{sec:intro}

Outdoor cameras used in navigation, surveillance, and remote sensing often record scenes veiled by fog, where suspended droplets scatter light, wash out contrast, and shift colors. In biomedical laboratories, widefield fluorescence microscopes face a different physical limit. The finite aperture of an objective lens blurs thin cellular filaments before a photon-limited sensor measures the image. Restoring clear, quantitative images from these degraded observations is a central optical inverse problem~\cite{koschmieder1924theorie,mccartney1976optics,goodman2017fourier}.

Although both tasks recover an underlying radiance field, they degrade spatial frequencies in opposite ways. Under Koschmieder's atmospheric scattering model~\cite{koschmieder1924theorie,he2011dcp,salazar2019morphological}, light fog reduces local contrast and adds ambient airlight while leaving part of the local edge structure intact. In fluorescence microscopy, by contrast, the point-spread function (PSF) acts as a spatial low-pass filter that suppresses or removes high frequencies before Poisson photon shot noise and detector readout noise enter the signal~\cite{goodman2017fourier,ray2026hazematching}. Discriminative networks such as the DehazeFormer restoration Transformer~\cite{song2023dehazeformer} achieve high accuracy on matched synthetic datasets, yet deterministic models trained on synthetic haze often lose color accuracy and radiometric consistency when tested on real fog-chamber photographs~\cite{ancuti2018ihaze,ancuti2018ohaze,ancuti2019densehaze,ancuti2020nhhaze}.

Diffusion and flow-matching generative models~\cite{ho2020ddpm,lipman2023flow,liu2023rectified} offer stronger learned priors for ill-posed inverse problems. To keep memory and compute manageable at high resolution, most diffusion restorers do not operate on raw image pixels. Instead, they run inside the compressed latent grid of a frozen pretrained variational autoencoder (VAE)~\cite{rombach2022ldm,yue2025resshift}, typically a discrete vector-quantized autoencoder (VQ-VAE, downsampling factor $f{=}4$) or a continuous KL-regularized autoencoder (KL-VAE, $f{=}8$).

Inserting a frozen natural-image autoencoder into quantitative optical restoration introduces three practical costs. First, these autoencoders are trained for perceptual synthesis of natural photographs rather than radiometric accuracy, so passing a clean reference image through the encoder and decoder $D(E(x))$ already blurs dense foliage, thin edges, and fluorescent filaments. Second, when restoration requires only one to four neural function evaluations (NFEs), the heavy convolutional encoder and decoder ($55$--$84\text{M}$ parameters) account for $28$--$49\%$ of the runtime at $256{\times}256$ (isolated timing) and $77$--$92\%$ on megapixel camera frames. Third, physical measurement operators such as a known optical transfer function (OTF) act directly on pixel intensities in the Fourier domain rather than on nonlinear latent codes, which complicates step-by-step data-consistency updates during sampling~\cite{zhu2023diffpir,song2024resample}.

This tension motivates a direct engineering question: what is gained and what is lost by restoring directly in pixel space, where a known image-formation operator can act on each intermediate estimate, compared with latent diffusion using frozen autoencoders and matched deterministic or classical baselines?

To answer this question without conflating architecture, loaders, or evaluation metrics, we evaluate 52 trained models across atmospheric dehazing and fluorescence microscopy under one unified codebase and explicitly reported training budgets:
\begin{enumerate}
    \item We separate representation space from local refinement by comparing pixel-space Just image Transformers (JiT)~\cite{li2026jit} against identical 256-token backbones inside two frozen autoencoders (ResShift's discrete VQ-VAE and Stable Diffusion's continuous KL-VAE), and by isolating the effect of a $2.6\text{k}$-parameter $3{\times}3$ residual head (\texttt{+ConvRef}; $0.9\text{k}$ parameters in grayscale).
    \item We measure real-camera transfer and megapixel scaling across four physical fog benchmarks (I-HAZE, O-HAZE, NH-HAZE, and Dense-Haze), contrasting pixel-space flow matching against an identical L1 regression control, Haze4K-retrained DehazeFormer-T (evaluated both natively and under matched Hann-windowed tiling), and the zero-parameter Dark Channel Prior (\texttt{BalancedDCP}) up to native $1600{\times}1200$ frames. Here Koschmieder's model guides the physical analysis, while the neural models restore images directly without estimating transmission or ambient light.
    \item We examine PSF-guided fluorescence restoration by separating HazeMatching's simulated-widefield to experimental-confocal benchmarks~\cite{ray2026hazematching} from controlled deconvolution with known simulated operators. Under both Gaussian PSFs and circular-pupil incoherent Abbe/Airy diffraction OTFs ($H(\rho) \equiv 0$ for $\rho \ge \rho_c$), we compare classical linear Wiener-FFT, iterative Poisson Richardson--Lucy, final-only Fourier projection, and interleaved pixel-space updates using both radial power spectra and phase-sensitive complex Fourier Ring Correlation (FRC).
\end{enumerate}

\section{Related Work}
\label{sec:related}

Optical image restoration sits at the intersection of two design choices: whether a generative prior operates in latent space or directly on raw pixels, and how an explicit physical forward model enters the reconstruction.

\paragraph{Latent vs.\ Pixel-Space Diffusion Restoration}
Latent diffusion models~\cite{rombach2022ldm} made high-resolution generation practical by running denoisers on downsampled autoencoder grids. Restoration frameworks such as ResShift~\cite{yue2025resshift} follow this design, shifting residuals across a few steps inside a frozen $f{=}4$ VQ-VAE. That compression lowers the cost of the denoiser, but leaves the reconstruction bounded by the fixed encoder and decoder. Recent work has begun revisiting raw pixel space without an autoencoder. Li and He~\cite{li2026jit} introduced Just image Transformers (JiT), showing that plain Vision Transformers (ViTs)~\cite{peebles2023dit} can train directly on raw pixel patches when they predict clean images $x_0$ on the low-dimensional image manifold while supervising velocity errors. Concurrent work such as PixRestore~\cite{sun2026pixrestore} applies pixel-space diffusion Transformers to general restoration, and HazeMatching~\cite{ray2026hazematching} uses pixel-space convolutional conditional flow matching for fluorescence microscopy dehazing without an explicit PSF operator. Our study builds directly on these developments through controlled comparisons that isolate representation space, prediction target, local residual refinement, tiling protocol, and forward-operator bandwidth across both atmospheric and microscopy regimes.

\paragraph{Physics-Guided Sampling and Optical Restoration Baselines}
When the measurement operator is known, iterative samplers can enforce data consistency during generation. In pixel space, Diffusion Posterior Sampling (DPS)~\cite{chung2023dps} uses likelihood gradients, while DiffPIR~\cite{zhu2023diffpir} inserts closed-form proximal plug-and-play updates at each denoising step. Carrying hard data consistency into latent diffusion, as in ReSample~\cite{song2024resample}, requires decoding intermediate latents back to pixels, solving an optimization subproblem, and re-encoding or resampling into the latent grid. Within optical engineering, diffusion priors and multi-degradation physical models have been applied to structured illumination microscopy super-resolution~\cite{yan2026sim} and underwater imaging~\cite{lv2025umienet}. Classical and morphological dark-channel priors~\cite{he2011dcp,salazar2019morphological} remain fast, training-free baselines for atmospheric haze, while hierarchical restoration Transformers such as DehazeFormer~\cite{song2023dehazeformer} anchor discriminative benchmarks. Finally, Blau and Michaeli~\cite{blau2018perception} showed that minimizing pixel-wise distortion (PSNR and SSIM) trades off against perceptual and textural fidelity (LPIPS and high-frequency energy). That framework explains why denoised pixel-space Transformers and speckle-synthesizing convolutional flows separate sharply on our Track 2A and 2C microscopy benchmarks, whereas our Track 2B proximal updates trace a different data-consistency trade-off that worsens LPIPS.

\section{Optical Forward Models and Pixel-Space Flow Matching}
\label{sec:method}

\subsection{Spectral Contrast Between Two Optical Forward Operators}
\label{sec:forward_models}

Let $x_0 \in [0, 1]^{C \times H \times W}$ be the clean radiance image we want to recover and $y \in [0, 1]^{C \times H \times W}$ be the degraded camera measurement, with $C{=}3$ color channels for dehazing and $C{=}1$ intensity channel for fluorescence microscopy. The two imaging regimes provide a useful testbed because they act on spatial frequencies in opposite ways.

\paragraph{Track 1: Atmospheric Scattering (Koschmieder Model)}
When a camera looks through fog or haze, direct light from objects weakens with distance while scattered ambient light brightens dark regions and flattens scene contrast. Koschmieder's single-scattering model~\cite{koschmieder1924theorie,mccartney1976optics,he2011dcp} writes the recorded pixel intensity at position $\mathbf{r}$ as
\begin{equation}
\label{eq:koschmieder}
\begin{aligned}
y(\mathbf{r}) &= T(\mathbf{r})\, x_0(\mathbf{r}) + \bigl(1 - T(\mathbf{r})\bigr)\, A, \\
T(\mathbf{r}) &= \exp\!\bigl(-\beta\, d(\mathbf{r})\bigr).
\end{aligned}
\end{equation}
Here $T(\mathbf{r}) \in (0, 1]$ is the scene transmission, $A \in \mathbb{R}^3$ is the ambient airlight color, $\beta$ is the atmospheric extinction coefficient, and $d(\mathbf{r})$ is the distance from the camera to the scene. When transmission is near $1$, the air is clear and $y(\mathbf{r}) \approx x_0(\mathbf{r})$; as fog thickens, $T(\mathbf{r})$ falls toward zero and the image fades toward $A$. Because $T(\mathbf{r})$ varies more slowly across an image than fine surface texture, Eq.~\eqref{eq:koschmieder} shrinks local contrast rather than applying a spatial blur kernel. As long as transmission has not collapsed to zero, local high-frequency edges remain partly visible in $y$. In this study, Eq.~\eqref{eq:koschmieder} guides our frequency analysis and dark-channel comparison; the neural dehazing networks predict $\hat{x}_0$ directly from $y$ without estimating $(T, A)$ or applying an atmospheric consistency projection.

\paragraph{Track 2: Band-Limited Fluorescence Microscopy and Abbe/Airy Diffraction}
In widefield fluorescence microscopy~\cite{goodman2017fourier}, light emitted by fluorescent labels passes through an objective lens with finite numerical aperture ($\mathrm{NA}$). The lens blurs every point source into a point-spread function (PSF) $h$, equivalently multiplying the image spectrum by the optical transfer function (OTF) $H = \mathcal{F}(h)$, before photon counting and camera electronics add noise:
\begin{align}
y &= \frac{1}{\alpha}\,\mathrm{Poisson}\!\bigl(\alpha\, (h * x_0)\bigr) + \eta_{\mathrm{read}}, \notag \\
h * x_0 &= \mathcal{F}^{-1}\!\bigl(H \cdot \mathcal{F}(x_0)\bigr). \label{eq:psf}
\end{align}
Here $\mathcal{F}$ is the 2D discrete Fourier transform with periodic boundary conditions, $\alpha$ controls the peak photon count (lower $\alpha$ means stronger signal-dependent shot noise), and $\eta_{\mathrm{read}} \sim \mathcal{N}(0, \sigma_r^2)$ is additive detector readout noise.

In our controlled deconvolution experiments (Track 2B), we apply Eq.~\eqref{eq:psf} to experimental confocal microtubule targets under two shift-invariant OTF models. The first is a smooth Gaussian approximation, $H_{\mathrm{Gauss}}(\rho) = \exp\!\bigl(-\tfrac{1}{2}(\pi \rho \sigma)^2\bigr)$, where $\rho \in [0, 1]$ is radial spatial frequency normalized to the Nyquist frequency $f_{\mathrm{Nyq}}$ and $\sigma$ is the spatial blur width in pixels. Because $H_{\mathrm{Gauss}}(\rho)$ stays strictly positive at every frequency, it attenuates fine details smoothly without imposing a hard resolution limit.

Real diffraction-limited microscopes obey a stricter physical bound. For an aberration-free circular pupil under incoherent fluorescence illumination~\cite{goodman2017fourier}, the OTF is the normalized autocorrelation of the circular aperture:
\begin{equation}
\label{eq:airy_otf}
H_{\mathrm{Airy}}(\rho) =
\begin{cases}
\frac{2}{\pi}\bigl[\arccos u - u\sqrt{1 - u^2}\bigr], & u = \rho/\rho_c < 1, \\[4pt]
0, & \rho \ge \rho_c.
\end{cases}
\end{equation}
Here $f_s = 1/\Delta x$ is the spatial sampling frequency for pixel pitch $\Delta x$, $f_{\mathrm{Nyq}} = f_s / 2$ is the Nyquist frequency, and $\rho_c = (2\,\mathrm{NA}/\lambda_{\mathrm{em}})/f_{\mathrm{Nyq}} = 4\,\mathrm{NA}/(\lambda_{\mathrm{em}} f_s)$ is the incoherent Abbe cutoff frequency on our normalized discrete FFT grid $\rho \in [0, 1]$. To make these dimensionless values concrete, at emission wavelength $\lambda_{\mathrm{em}}{=}520\,\text{nm}$ and pixel pitch $\Delta x{=}65\,\text{nm}$ ($f_{\mathrm{Nyq}}{=}7.69\,\mu\text{m}^{-1}$), cutoffs of $\rho_c{=}0.45$ and $0.28$ correspond to $\mathrm{NA} \approx 0.90$ and $0.56$. Unlike the Gaussian filter, $H_{\mathrm{Airy}}(\rho)$ is identically zero across the entire diffraction nullspace $\rho \ge \rho_c$, so no information above $\rho_c$ enters the noiseless blurred image $h * x_0$.

\subsection{Manifold-Aligned Pixel-Space Flow Matching (JiT)}
\label{sec:jit}

Conditional flow matching~\cite{lipman2023flow,liu2023rectified} restores an image by moving along a straight path from Gaussian noise $\epsilon \sim \mathcal{N}(0, I)$ at time $t{=}0$ to the clean image $x_0$ (linearly rescaled to $[-1, 1]$) at $t{=}1$, guided by the degraded observation $y$:
\begin{equation}
\label{eq:interpolant}
z_t = t\, x_0 + (1 - t)\, \epsilon, \qquad v = \frac{\mathrm{d}z_t}{\mathrm{d}t} = x_0 - \epsilon, \qquad t \in [0, 1].
\end{equation}
Here $z_t$ is the intermediate noisy state and $v$ is the constant velocity pointing from the initial noise toward the clean image. At test time, we start from $z_0 = \epsilon$ and take $K$ deterministic Euler steps to reach $t{=}1$:
\begin{equation}
\label{eq:euler}
z_{t_{k+1}} = z_{t_k} + (t_{k+1} - t_k)\, \hat{v}_\theta(z_{t_k}, t_k, y), \qquad k = 0, \dots, K{-}1,
\end{equation}
where $\hat{v}_\theta$ is the network's predicted velocity at step $k$. Because the target trajectories are straight, even $K{=}1$ or $K{=}4$ steps can yield accurate restorations.

Following Just image Transformers (JiT)~\cite{li2026jit}, we concatenate the noisy state and degraded input along the channel axis, $[z_t, y] \in \mathbb{R}^{2C \times H \times W}$, and feed raw pixel patches directly into a plain Diffusion Transformer~\cite{peebles2023dit} with no VAE. Each $p{\times}p$ patch passes through a low-rank two-layer linear projection (\texttt{BottleneckPatchEmbed}) of dimension $d_{\mathrm{bn}} \ll C p^2$: $d_{\mathrm{bn}}{=}96$ for RGB JiT-S/16 ($Cp^2{=}768$), $128$ for JiT-B/16, and $24$ for grayscale JiT-S/8 ($Cp^2{=}64$). Twelve Transformer blocks then process the 256 spatial tokens using 2D Rotary Position Embeddings (RoPE)~\cite{su2024rope}, RMSNorm, SwiGLU feed-forward layers, AdaLN-Zero timestep conditioning, and learnable in-context tokens.

This patch bottleneck determines which training target can converge. Clean natural or optical patches $x_0$ concentrate on a low-dimensional manifold and can be represented well inside $d_{\mathrm{bn}} \ll Cp^2$ dimensions, whereas isotropic noise $\epsilon$ and exact velocity $v = x_0 - \epsilon$ fill all $Cp^2$ pixel dimensions~\cite{li2026jit}. JiT resolves this mismatch by predicting the clean image $\hat{x}_\theta(z_t, t, y)$ directly and computing the loss on its implied velocity:
\begin{align}
\hat{v}_\theta &= \frac{\hat{x}_\theta(z_t, t, y) - z_t}{\max(1 - t,\, t_{\mathrm{eps}})}, \notag \\
\mathcal{L}_{\mathrm{JiT}}(\theta) &= \mathbb{E}_{t, \epsilon}\!\left[\left\| \hat{v}_\theta - \frac{x_0 - z_t}{\max(1 - t,\, t_{\mathrm{eps}})} \right\|_2^2\right]. \label{eq:jit_loss}
\end{align}
When $\hat{x}_\theta$ matches $x_0$, the implied velocity $\hat{v}_\theta$ matches the true velocity and the loss vanishes. We sample flow times from $\mathrm{logit}(t) \sim \mathcal{N}(-0.8, 0.8^2)$ and clamp the denominator with $t_{\mathrm{eps}}{=}0.05$ to keep gradients bounded near $t{=}1$. To isolate the effect of the training target on the exact same backbone, we test five objectives: deterministic L1 regression (\texttt{Det-L1}, with $z_t{\equiv}0$ and $t{\equiv}0$), direct noise prediction (\texttt{FM-}$\epsilon$), direct velocity prediction (\texttt{FM-}$v$), direct clean MSE (\texttt{FM-}$x_0$), and \texttt{JiT} ($x_0{+}v$-loss, Eq.~\eqref{eq:jit_loss}).

\subsection{Lightweight Pixel-Space Residual Refinement (+ConvRef)}
\label{sec:convref}

A plain Vision Transformer decodes each $p{\times}p$ token through an independent linear projection. Because neighboring patches do not share pixel-level filtering at the output layer, raw pixel ViTs can soften high spatial frequencies and leave faint periodic harmonics at multiples of $N/p$ in the Fourier spectrum.

Rather than reintroducing a $55$--$84\text{M}$-parameter autoencoder, we attach a minimal pixel-space residual head (\texttt{+ConvRef}) made of two $3{\times}3$ convolutions with 32 hidden channels and a SiLU nonlinearity. This head adds only $2{,}627$ parameters ($+0.008\%$) for RGB dehazing ($6{\to}32{\to}3$) and $897$ parameters ($+0.003\%$) for grayscale microscopy ($2{\to}32{\to}1$):
\begin{equation}
\label{eq:convref}
\hat{x}_0 = \hat{x}_{\mathrm{ViT}}(z_t, t, y) + \mathcal{R}_{3\times 3}\!\bigl([\hat{x}_{\mathrm{ViT}}(z_t, t, y),\, y]\bigr).
\end{equation}
Here $\hat{x}_{\mathrm{ViT}}$ is the unpatchified Transformer output and $\mathcal{R}_{3\times 3}$ is zero-initialized in its final layer so training begins from the pure ViT prediction. Because $\mathcal{R}_{3\times 3}$ sees both $\hat{x}_{\mathrm{ViT}}$ and the degraded image $y$ across patch boundaries, its benefit should depend on the imaging physics. In atmospheric haze, where local edge detail still survives in $y$, the local skip path can stitch patch boundaries and restore sharp contrast. In fluorescence microscopy, where the optical PSF has already erased fine detail in $y$, a $3{\times}3$ skip connection has far less high-frequency signal to transfer.

\subsection{Fourier Proximal Consistency (+Phys), Nullspace Physics, and Hann Tiling}
\label{sec:phys_tiling}

\paragraph{Interleaved vs.\ Final-Only Fourier Proximal Updates (+Phys)}
When the shift-invariant OTF $H = \mathcal{F}(h)$ is known (Track 2B), working directly in pixels allows us to pull each network estimate $\hat{x}_0^{(k)}$ toward consistency with the camera measurement $y$ in closed form~\cite{zhu2023diffpir}. Minimizing the quadratic trade-off between measurement fit and proximity to the network output gives one FFT filter step:
\begin{align}
\tilde{x}_0^{(k)} &= \arg\min_{x} \frac{1}{2}\|h * x - y\|_2^2 + \frac{\lambda}{2}\|x - \hat{x}_0^{(k)}\|_2^2 \notag \\
&= \mathcal{F}^{-1}\!\left(\frac{\overline{H}\,\mathcal{F}(y) + \lambda\,\mathcal{F}(\hat{x}_0^{(k)})}{|H|^2 + \lambda}\right). \label{eq:prox_fft}
\end{align}
Here $\overline{H}$ is the complex conjugate of $H$, and $\lambda > 0$ controls how strongly the update trusts the network prediction relative to the noisy measurement. A large $\lambda$ keeps $\tilde{x}_0^{(k)}$ close to $\hat{x}_0^{(k)}$, whereas a small $\lambda$ enforces a tight forward fit to $y$. Because Eq.~\eqref{eq:prox_fft} uses a quadratic Gaussian data term rather than an exact Poisson log-likelihood, setting $\lambda$ too small pushes the normalized forward residual $\|h*\tilde{x}_0 - y\|_2 / \|y\|_2$ below the true photon-noise floor $\|h*x_0 - y\|_2 / \|y\|_2$ and amplifies shot noise inside the passband.

Working in pixel space also exposes an important difference between applying Eq.~\eqref{eq:prox_fft} once at the end (\emph{final-only}, as required for single-step models and post-hoc latent baselines) and applying it after every intermediate ODE step (\emph{interleaved}, advancing Eq.~\eqref{eq:euler} with $\tilde{v}^{(k)} = (\tilde{x}_0^{(k)} - z_{t_k}) / \max(1 - t_k, t_{\mathrm{eps}})$). Under the circular-pupil Abbe OTF in Eq.~\eqref{eq:airy_otf}, $H_{\mathrm{Airy}}(\mathbf{k}) \equiv 0$ everywhere above the cutoff ($|\mathbf{k}| \ge \rho_c$). Plugging $H{=}0$ into Eq.~\eqref{eq:prox_fft} reduces the update to $\mathcal{F}(\tilde{x}_0)(\mathbf{k}) = \mathcal{F}(\hat{x}_0)(\mathbf{k})$, so prior to $[0, 1]$ intensity clamping a final-only projection cannot change any frequency above $\rho_c$. When the same step is interleaved at steps $k = 0, \dots, K{-}2$, however, the updated estimate re-enters the nonlinear Transformer at the next step and changes the network's out-of-band output as well. Section~\ref{sec:res_airy} uses both radial power spectra and phase-sensitive complex Fourier Ring Correlation (FRC) to separate out-of-band energy changes from true phase-coherent recovery.

\paragraph{2D Hann-Windowed Overlapping Tiling}
Models trained on $256{\times}256$ crops must process larger photographs ($512{\times}512$ and native $1600{\times}1200$) without leaving visible seams between tiles. We therefore split $y$ into overlapping $256{\times}256$ tiles (stride $128$ at $512{\times}512$, giving $3{\times}3{=}9$ tiles; stride $192$ at $1600{\times}1200$, giving $6{\times}8{=}48$ tiles), run tiles in mini-batches, and blend them with a strictly positive 2D raised-cosine Hann weight mask:
\begin{equation}
\label{eq:hann}
\begin{aligned}
W(u, v) &= w(u)\,w(v), \\
w(u) &= 0.05 + 0.95\,\sin^2\!\left(\frac{\pi u}{T - 1}\right).
\end{aligned}
\end{equation}
Here $(u, v)$ indexes pixel coordinates within each $T{\times}T$ tile ($T{=}256$), and the accumulated output is normalized pixel-wise by $\sum_m W_m(u, v)$. The raised floor of $0.05$ prevents division by small weights at image borders while smoothly fading tile edges. To keep high-resolution comparisons fair, we evaluate DehazeFormer-T both on full frames natively and under this exact Hann-tiled schedule.

\section{Experimental Protocol, Benchmark Provenance, and Metrics}
\label{sec:setup}

\subsection{Dataset Provenance and Exact Test Denominators}
\label{sec:datasets}

All experiments use public optical imaging benchmarks split across two tracks.

\paragraph{Track 1: Atmospheric Dehazing}
Every learned dehazing model is trained exclusively on the $3{,}000$ synthetic training scenes of the \texttt{Haze4K} dataset~\cite{liu2021haze4k} at $256{\times}256$ resolution with horizontal flips. To test both matched synthetic performance and real-world domain shift, we evaluate across seven test splits totaling $2{,}185$ image pairs. Three splits are synthetic: \texttt{Haze4K-ID} ($1{,}000$ pairs), \texttt{SOTS-Indoor} ($500$ pairs), and \texttt{SOTS-Outdoor} ($500$ pairs) from RESIDE~\cite{li2019reside}. Four splits come from physical fog-chamber cameras: \texttt{I-HAZE} ($30$ indoor DSLR scenes from the public NTIRE 2018 release~\cite{ancuti2018ihaze,ancuti2018ntire}, compared with $35$ total scenes described in the ACIVS paper), \texttt{O-HAZE} ($45$ outdoor scenes from NTIRE 2018~\cite{ancuti2018ohaze,ancuti2018ntire}), \texttt{NH-HAZE} ($55$ non-homogeneous $1600{\times}1200$ scenes~\cite{ancuti2020nhhaze}), and \texttt{Dense-Haze} ($55$ dense-fog $1600{\times}1200$ scenes from NTIRE 2019~\cite{ancuti2019densehaze,ancuti2019ntire}, compared with the $33$-scene outdoor ICIP subset). For $256{\times}256$ and $512{\times}512$ tests, full-resolution photographs are downsampled with area interpolation; native-resolution tests use unmodified $1600{\times}1200$ \texttt{NH-HAZE} and \texttt{Dense-Haze} frames ($110$ scenes).

\paragraph{Track 2: Fluorescence Microscopy and Controlled PSF Deconvolution}
Tracks 2A and 2C adopt the official \texttt{HazeMatching} fluorescence microscopy datasets~\cite{ray2026hazematching}, which pair Microsim-simulated widefield-like inputs with experimentally acquired confocal targets. Neither dataset contains experimentally acquired widefield inputs (co-acquired widefield/confocal benchmarks such as \texttt{Organoids1} and \texttt{Organoids2} remain future work; Section~\ref{sec:discussion}). The \texttt{microtubule} split provides $3{,}016$ training crops of $128{\times}128$ and $5$ full-field test images center-cropped from $624$ to $512$ pixels and partitioned into $80$ non-overlapping $128{\times}128$ tiles. The \texttt{zebrafish} split provides $3{,}000$ training crops and $3$ full-field test channels partitioned into $192$ non-overlapping $128{\times}128$ tiles.

For controlled operator-guided deconvolution (Track 2B), we degrade the $80$ experimental confocal microtubule test tiles using Eq.~\eqref{eq:psf} under two simulated OTF families. The Gaussian PSF family is trained over $\sigma \in [1.5, 2.5]\,$px ($\alpha{=}80, \sigma_r{=}0.015$) and tested in-distribution on \texttt{PSF-ID} ($\sigma{=}2.0, \alpha{=}80, \sigma_r{=}0.015$) and out-of-distribution on \texttt{PSF-OOD} ($\sigma{=}3.5, \alpha{=}50, \sigma_r{=}0.025$), jointly widening the blur and increasing noise. The circular-pupil Abbe/Airy family (Eq.~\eqref{eq:airy_otf}) is trained over $\rho_c \in [0.35, 0.55]$ ($\alpha{=}80, \sigma_r{=}0.015$) and tested on \texttt{Airy-ID} ($\rho_c{=}0.45, \alpha{=}80, \sigma_r{=}0.015$) and \texttt{Airy-OOD} ($\rho_c{=}0.28, \alpha{=}50, \sigma_r{=}0.025$), jointly narrowing the passband and increasing noise. All Track 2 models are trained with a single random seed ($1$ seed) and evaluated on all $80$ microtubule or $192$ zebrafish tiles.

\subsection{Architectures, Training Budgets, and Evaluation Coverage}
\label{sec:baselines}

All models share one codebase, identical data loaders, and the same evaluation GPU (a single NVIDIA GeForce RTX 5060 Ti with $16.3\,$GB VRAM). Transformers and DehazeFormer-T run in \texttt{bfloat16} mixed precision; ResShift uses FP32 by default for its VQ-VAE diffusion schedule and is also benchmarked under matched \texttt{bfloat16} and matched tile batch sizes, where its PSNR and SSIM remain within $0.01\,$dB at $1600{\times}1200$ ($0.04\,$dB at $256{\times}256$) of FP32. Because encoding and decoding through frozen autoencoders is substantially slower per training step than pixel patching, latent and pixel models use different, explicitly reported training budgets: $160\text{k}$--$192\text{k}$ image presentations for frozen-VAE latent models, $800\text{k}$ for Track 1 pixel models, and $400\text{k}$ for retrained DehazeFormer-T.

\paragraph{Frozen-Autoencoder Latent Baselines}
We include three latent diffusion models built on two widely used frozen checkpoints. First, official \emph{ResShift}~\cite{yue2025resshift} pairs its frozen discrete VQ-VAE ($55.3\text{M}$ parameters, $f{=}4$, $3$ latent channels) with \texttt{UNetModelSwin} ($43.6\text{M}$ in Track 1, $36.7\text{M}$ in Track 2; $4$ residual-shifting steps; $12\text{k}$ steps at batch size $16$). Second, \emph{Latent-JiT (VQ-f4)} places the identical 256-token JiT-S backbone ($32.6\text{M}$, $87.9\text{M}$ total) inside that same frozen VQ-VAE ($10\text{k}{\times}16$ in Track 1; $12\text{k}{\times}16$ in Track 2). Third, \emph{Latent-JiT (KL-f8)} places the same JiT-S backbone ($116.3\text{M}$ total) inside Stable Diffusion's frozen continuous KL-VAE ($83.65\text{M}$, $f{=}8$, $4$ channels, deterministic posterior mode; same step counts). Because these two checkpoints differ in downsampling factor, quantization, architecture, and pretraining corpus, our comparison characterizes these widely used frozen autoencoders rather than bounding task-adapted VAEs.

\paragraph{Pixel-Space Transformers}
In Track 1, we train \emph{Pixel-JiT-S/16} ($33.1\text{M}$ parameters, $256$ tokens) and \emph{Pixel-JiT-B/16} ($130.6\text{M}$) for $25\text{k}$ steps at batch size $32$. In Track 2, we train \emph{Pixel-JiT-S/8} ($32.6\text{M}$, $256$ tokens) for $20\text{k}$ steps with \texttt{+ConvRef} and for $25\text{k}$ steps in no-ConvRef ablations, also at batch size $32$. All pixel Transformers use AdamW ($\text{lr}{=}2{\times}10^{-4}$, cosine decay, EMA $0.999$). Core Track 1 arms reported in Tables~\ref{tab:track1_dehazing} and~\ref{tab:supp_multiseed_real} (\texttt{Pixel-JiT-S/16} $x_0{+}v$, \texttt{JiT+ConvRef}, and \texttt{Det-L1+ConvRef}) are replicated across $3$ random seeds (with additional exploratory single- and multi-seed checkpoints included in the $52$-model suite).

\paragraph{External, Convolutional, and Classical Baselines}
For atmospheric dehazing, we compare against \emph{DehazeFormer-T} ($0.69\text{M}$ parameters)~\cite{song2023dehazeformer} using both its official RESIDE weights and a version retrained from scratch on our exact Haze4K split ($25\text{k}$ steps, batch size $16$, L1 loss, EMA), together with the training-free CUDA dark-channel prior \emph{BalancedDCP}~\cite{he2011dcp}. For microscopy, we include official pretrained \emph{HazeMatching} ($3.7\text{M}$ pixel-space \texttt{CCFMUNet})~\cite{ray2026hazematching} and retrained \emph{Pixel-UNet} controls ($20\text{k}{\times}32$ in Track 2A/2B, $15\text{k}{\times}32$ in Track 2C). On Track 2B deconvolution, we also evaluate three non-learned classical baselines: DC-preserving zero-prior \emph{Classical Wiener-FFT} ($\bar{y} + \mathcal{F}^{-1}(\overline{H}\mathcal{F}(y - \bar{y})/(|H|^2{+}\lambda))$, where $\bar{y}$ is the spatial mean of $y$, maintaining unit DC gain while zeroing frequencies where $H{=}0$), iterative Poisson maximum-likelihood \emph{Richardson--Lucy} ($1$--$20$ iterations), and input-anchored \emph{Prox-Tikhonov} (Eq.~\eqref{eq:prox_fft} with $\hat{x}_0{=}y$, which retains raw Fourier coefficients of $y$ where $H{=}0$).

\paragraph{Evaluation Coverage}
Every real-camera haze dataset ($185$ scenes) and every microscopy benchmark ($80$ microtubule tiles and $192$ zebrafish tiles) is evaluated at $100\%$ for all models. On synthetic dehazing (\texttt{Haze4K} $N{=}1{,}000$, \texttt{SOTS-Indoor} $N{=}500$, \texttt{SOTS-Outdoor} $N{=}500$), all primary models, autoencoder reconstructions, \texttt{DehazeFormer-T}, \texttt{Latent-JiT (KL-f8)}, all 3-seed \texttt{+ConvRef} runs, \texttt{ResShift}, and \texttt{Pixel-JiT-B/16} are evaluated at $100\%$. Exploratory no-\texttt{ConvRef} / objective-collapse ablations and \texttt{Latent-JiT (VQ-f4)} use a deterministic $n{=}100$ synthetic subset, flagged with $^\dagger$ in every table.

\subsection{Evaluation Metrics and Statistical Testing}
\label{sec:metrics}

To capture distortion, perceptual realism, spectral artifacts, and optical consistency, we group our metrics into three families.

First, standard image fidelity is measured with Peak Signal-to-Noise Ratio (\textbf{PSNR}, higher is better) and Structural Similarity (\textbf{SSIM}, higher is better)~\cite{wang2004ssim}. Perceptual similarity uses AlexNet \textbf{LPIPS} (lower is better)~\cite{zhang2018lpips}, and chromatic accuracy on RGB photographs uses \textbf{CIEDE2000} ($\Delta E_{00}$, lower is better)~\cite{sharma2005ciede2000}.

Second, four spatial-frequency and boundary diagnostics expose artifacts that PSNR can hide. Sobel Gradient Magnitude Error (\textbf{GME}, lower is better) measures edge sharpness error, while 1-pixel-tolerant adaptive Canny \textbf{Edge-F1} (higher is better) measures full-image edge overlap; when ground-truth images contain broadband photon shot noise (as in experimental confocal microscopy), noisy inputs or collapsed outputs can attain high Edge-F1 ($\approx 0.56$) via noise-triggered edges, so Edge-F1 must be interpreted jointly with PSNR, SSIM, and phase-sensitive FRC. Upper-Nyquist radial $\log_{10}$ Power Spectral Density error over $\rho \in [0.45, 0.95]$ (\textbf{rPSD-High}, lower is better) quantifies how closely a method matches high-frequency energy, and \textbf{PatchSeam} (lower is better) measures excess 2D log-FFT magnitude at Transformer patch harmonics $k(N/p)$ where block grids appear.

Third, for PSF-guided microscopy we evaluate normalized forward consistency $\mathrm{PhysRes} = \|h * \hat{x} - y\|_2 / \|y\|_2$ relative to the true noisy observation residual $\|h * x_0 - y\|_2 / \|y\|_2$. Under circular-pupil Abbe/Airy diffraction, we split both radial $\log_{10}$-PSD error (\textbf{InB} and \textbf{OutB}, lower is better) and phase-sensitive complex Fourier Ring Correlation ($\mathbf{FRC}_{\mathbf{in}}$ and $\mathbf{FRC}_{\mathbf{out}}$, higher is better) strictly at the cutoff $\rho_c$ into in-band ($\rho \in [0.02, \rho_c)$) and beyond-cutoff ($\rho \in [\rho_c, 0.95]$) regions. Radial PSD errors are evaluated after $[0, 1]$ intensity clamping using a 2D spatial Hann window (with floor $\epsilon{=}10^{-10}$) to suppress non-periodic boundary leakage; consequently, even when a linear Wiener filter zeroes all Fourier coefficients above $\rho_c$ prior to clamping, its measured \texttt{OutB} varies with $\lambda$ due to Hann-window sidelobe leakage proportional to residual in-band energy (for $\lambda \ge 0.04$) and nonlinear clamping harmonics when aggressive inversion saturates $[0, 1]$ ($\lambda \le 0.01$). Separating magnitude (\texttt{OutB}) from complex correlation ($\mathrm{FRC}_{\mathrm{out}}$) is essential because matching noise power alone lowers \texttt{OutB} while leaving $\mathrm{FRC}_{\mathrm{out}}$ near zero. On real-camera dehazing ($256{\times}256$ and $1600{\times}1200$), we pair 3-seed standard deviations with $10{,}000$-resample scene-level paired bootstrap $95\%$ confidence intervals on \texttt{seed0} checkpoints. All inference runtimes report median per-image wall-clock latency after warmup, specifying both numerical precision and tile batch size.

\section{Results and Analysis}
\label{sec:results}

\subsection{Track 1: Representation, Parameterization, and Local Residual Refinement}
\label{sec:res_t1}

\begin{figure*}[htbp]
\centering
\includegraphics[width=\textwidth]{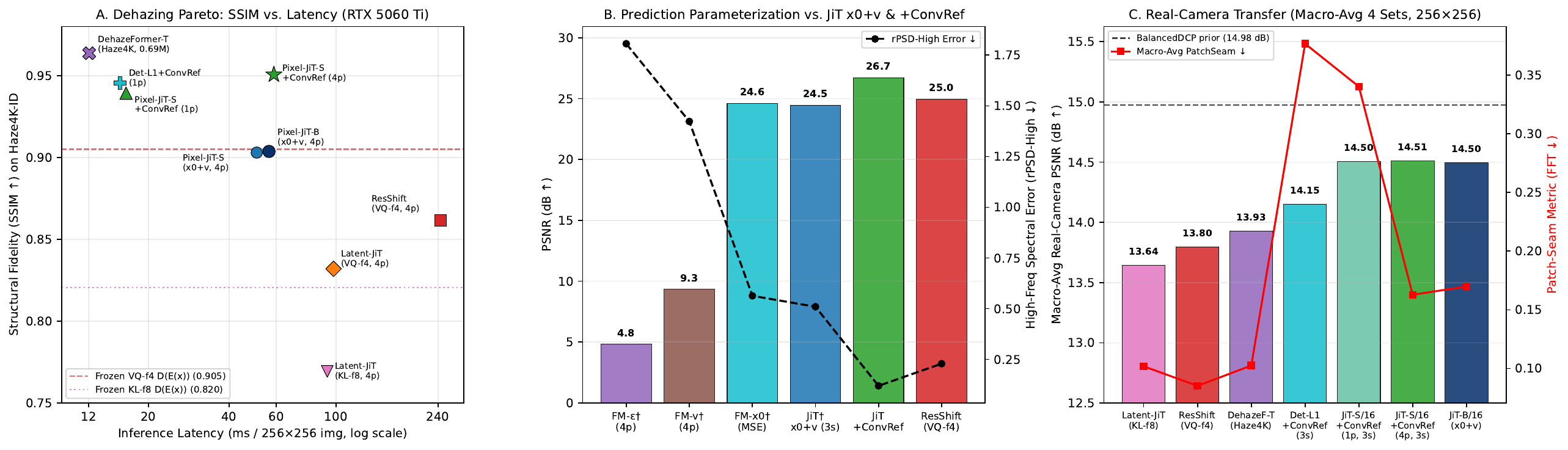}
\caption{Track 1 Dehazing at $256{\times}256$ on $1{\times}$ RTX 5060 Ti. \textbf{(A)} Structural fidelity (SSIM) vs.\ inference latency on Haze4K-ID relative to clean-image reconstruction $D(E(x))$ of the two frozen autoencoders. \textbf{(B)} Objective parameterization comparison on the same $33.1\text{M}$ pixel ViT: collapse of FM-$\epsilon$/FM-$v$ vs.\ stable convergence of JiT ($x_0{+}v$) and high-frequency spectral error reduction from +ConvRef ($\dagger$ marks $n{=}100$ subset bars; see Table~\ref{tab:track1_dehazing}). \textbf{(C)} Real-camera macro-average PSNR and FFT PatchSeam across I-HAZE, O-HAZE, NH-HAZE, and Dense-Haze, with the zero-parameter BalancedDCP reference ($14.98\,$dB) marked.}
\label{fig:fig1}
\end{figure*}

Restoring images directly in pixels raises three basic questions: which flow-matching target converges on a bottlenecked Vision Transformer, how a pure pixel model compares with frozen-VAE latent models, and how much of the final quality comes from local pixel refinement. Table~\ref{tab:track1_dehazing} and Fig.~\ref{fig:fig1} separate these three factors at $256{\times}256$ on synthetic \texttt{Haze4K-ID} and across the unweighted macro-average of all four real-camera benchmarks (complete per-dataset real-camera, synthetic SOTS, and autoencoder tables appear in Appendix~\ref{app:supp}, Tables~\ref{tab:supp_multiseed_real}--\ref{tab:supp_vae}; Fig.~\ref{fig:fig5}A summarizes the clean-image autoencoder ceilings).

\begin{table*}[htbp]
\centering
\caption{Track 1 Dehazing ($256{\times}256$, $1{\times}$ RTX 5060 Ti): \texttt{Haze4K-ID} ($N{=}1{,}000$, or $n{=}100^\dagger$ for exploratory ablations) and unweighted macro-average across all four real-camera benchmarks (I-HAZE $30$, O-HAZE $45$, NH-HAZE $55$, Dense-Haze $55$; $100\%$ for every row). Standalone autoencoder $D(E(x))$ rows measure clean-image pass-through without dehazing. Bold marks best overall; underline marks best converged learned model on real-camera macro-average.}
\label{tab:track1_dehazing}
\scriptsize
\setlength{\tabcolsep}{3.8pt}
\resizebox{\textwidth}{!}{%
\begin{tabular}{lcccccccccc}
\toprule
Method & Params & ID PSNR$\uparrow$ & ID SSIM$\uparrow$ & ID LPIPS$\downarrow$ & ID GME$\downarrow$ & ID rPSD-H$\downarrow$ & Real PSNR$\uparrow$ & Real SSIM$\uparrow$ & Real Seam$\downarrow$ & ms$\downarrow$ \\
\midrule
Input (Hazy) & 0 & 17.13 & 0.8232 & 0.1152 & 0.0890 & 0.4068 & 12.45 & 0.5161 & 0.064 & 0.0 \\
Frozen VQ-$f4$ $D(E(x))$ (clean GT)$^\mathsection$ & 55.3M & 29.97 & 0.9051 & 0.0322 & 0.0687 & 0.0789 & 27.00 & 0.8090 & 0.071 & 73.8 / 49.2 \\
Frozen KL-$f8$ $D(E(x))$ (clean GT)$^\mathsection$ & 83.7M & 27.18 & 0.8205 & 0.0576 & 0.0988 & 0.1540 & 24.68 & 0.6688 & 0.094 & 64.4 / 43.0 \\
\midrule
BalancedDCP (CUDA prior) & 0 & 20.33 & 0.8963 & 0.0771 & 0.0609 & 0.1139 & \textbf{14.98} & \textbf{0.6251} & \textbf{0.064} & \textbf{0.9} \\
DehazeFormer-T (RESIDE pretrained) & 0.69M & 19.60 & 0.8824 & 0.0749 & 0.0597 & 0.1115 & 12.91 & 0.5099 & 0.100 & 13.5 \\
DehazeFormer-T (Haze4K retrained) & 0.69M & \textbf{28.20} & \textbf{0.9638} & \textbf{0.0219} & \textbf{0.0301} & \textbf{0.0549} & 13.93 & \underline{0.6001} & 0.102 & 12.0 \\
\midrule
ResShift (VQ-VAE + SwinUNet, 4p)$^\mathsection$ & 98.9M & 24.96 & 0.8616 & 0.0791 & 0.0911 & 0.2289 & 13.80 & 0.5045 & \underline{0.093} & 245.5 \\
Latent-JiT-S/4 (VQ-VAE $f{=}4$, 4p)$^\dagger$ & 87.9M & 24.30 & 0.8320 & 0.1138 & 0.1032 & 0.3416 & 13.96 & 0.4683 & 0.139 & 98.0 \\
Latent-JiT-KL-S/2 (KL-VAE $f{=}8$, 4p) & 116.3M & 23.02 & 0.7693 & 0.0935 & 0.1169 & 0.1738 & 13.64 & 0.4435 & 0.102 & 92.8 \\
\midrule
Pixel-JiT-S/16 FM-$\epsilon$ (4p)$^\dagger$ & 33.1M & 4.84 & 0.0029 & 1.5387 & 1.2896 & 1.8063 & 5.17 & 0.0030 & 0.101 & 49.9 \\
Pixel-JiT-S/16 FM-$v$ (4p)$^\dagger$ & 33.1M & 9.33 & 0.0483 & 1.3786 & 0.7136 & 1.4231 & 8.18 & 0.0274 & 0.078 & 49.7 \\
Pixel-JiT-S/16 FM-$x_0$-MSE (4p)$^\dagger$ & 33.1M & 24.63 & 0.8954 & 0.1345 & 0.0720 & 0.5634 & 14.10 & 0.5209 & 0.292 & 50.4 \\
Pixel-JiT-S/16 $x_0{+}v$-loss (4p, 3s)$^\dagger$ & 33.1M & 24.46 & 0.9014 & 0.1144 & 0.0675 & 0.5096 & 14.47 & 0.5345 & 0.235 & 49.9 \\
Pixel-JiT-B/16 $x_0{+}v$-loss (4p) & 130.6M & 26.43 & 0.9037 & 0.0738 & 0.0657 & 0.3143 & 14.50 & 0.5344 & 0.170 & 56.3 \\
Pixel-JiT-S/16 Det-L1+ConvRef (1p, 3s) & 33.1M & 26.97 & 0.9455 & 0.0369 & 0.0441 & 0.1306 & 14.15 & 0.5832 & 0.377 & 15.7 \\
Pixel-JiT-S/16 $x_0{+}v$+ConvRef (1p, 3s) & 33.1M & 26.31 & 0.9393 & 0.0378 & 0.0448 & 0.1210 & 14.50 & 0.5936 & 0.340 & 16.5 \\
Pixel-JiT-S/16 $x_0{+}v$+ConvRef (4p, 3s) & 33.1M & 26.72 & 0.9507 & 0.0333 & 0.0397 & 0.1196 & \underline{14.51} & 0.5980 & 0.163 & 58.7 \\
\bottomrule
\multicolumn{11}{l}{\scriptsize $^\mathsection$Latencies are measured in the full-split evaluation loop (standalone AE shown as FP32 / \texttt{bf16}). In a unified isolated $256^2$ loop (\hyperref[supp:note_s1]{Supplementary Note~S1}),}\\
\multicolumn{11}{l}{\scriptsize \phantom{$^\mathsection$}4-step Pixel-JiT+ConvRef takes $44.6\,$ms (\texttt{bf16}) vs.\ $178.1\,$ms (\texttt{bf16}) / $190.2\,$ms (FP32) for ResShift ($4.0\times$--$4.3\times$ speedup) and $87.3\,$ms for Latent-JiT KL.}\\
\end{tabular}%
}
\end{table*}

\paragraph{Prediction Target on Bottlenecked Pixel Transformers}
On the identical $33.1\text{M}$-parameter pixel ViT, standard diffusion targets collapse completely. Predicting noise (\texttt{FM-}$\epsilon$) stalls at $4.84\,$dB on \texttt{Haze4K-ID}, and predicting velocity directly (\texttt{FM-}$v$) reaches only $9.33\,$dB (Fig.~\ref{fig:fig1}B). Switching to clean-image prediction restores stable training (\texttt{FM-}$x_0$-MSE: $24.63\,$dB), directly confirming Li and He's bottleneck-subspace analysis~\cite{li2026jit}. Weighting that clean prediction in velocity space (\texttt{JiT} $x_0{+}v$) improves LPIPS from $0.135$ to $0.114$, lowers gradient error GME from $0.072$ to $0.068$, and raises real-camera PSNR from $14.10$ to $14.47\,$dB.

\paragraph{Pure Pixel Space vs.\ Two Frozen Autoencoders}
Even before any dehazing network runs, passing clean reference photographs through the frozen autoencoders degrades fine scene structure (Table~\ref{tab:supp_vae}). Frozen \texttt{VQ-VAE} ($f{=}4$) reconstructs clean \texttt{Haze4K-ID} at $29.97\,$dB ($0.9051$ SSIM) and drops to $0.732$--$0.754$ SSIM on outdoor foliage (\texttt{NH-HAZE}, \texttt{O-HAZE}), costing $73.8\,$ms in FP32 ($49.2\,$ms in \texttt{bfloat16}). Frozen \texttt{KL-VAE} ($f{=}8$) compresses space twice as aggressively and drops further to $27.18\,$dB ($0.8205$ SSIM) on \texttt{Haze4K-ID} and $0.548$--$0.587$ SSIM outdoors ($64.4$/$43.0\,$ms).

Without \texttt{+ConvRef}, pure \texttt{Pixel-JiT-S/16} already outperforms both \texttt{Latent-JiT (VQ-f4)} and \texttt{Latent-JiT (KL-f8)} in PSNR and SSIM on matched $n{=}100$ \texttt{Haze4K-ID} ($24.78$ vs.\ $24.30$ and $23.47\,$dB; \hyperref[supp:note_s1]{Supplementary Note~S1}) and across all $185$ real-camera scenes ($14.47$ vs.\ $13.96$ and $13.64\,$dB; SSIM $0.535$ vs.\ $0.468$ and $0.444$) while running almost twice as fast ($49.9$ vs.\ $98.0$ and $92.8\,$ms). However, decoding $16{\times}16$ pixel patches independently leaves a clear spectral weakness: pure \texttt{Pixel-JiT-S/16} trails both latent models in upper-Nyquist spectral error (\texttt{rPSD-High} $0.496$ vs.\ $0.342$ and $0.180$ on matched $n{=}100$) and real-camera \texttt{PatchSeam} ($0.235$ vs.\ $0.139$ and $0.102$).

\begin{figure*}[htbp]
\centering
\includegraphics[width=\textwidth]{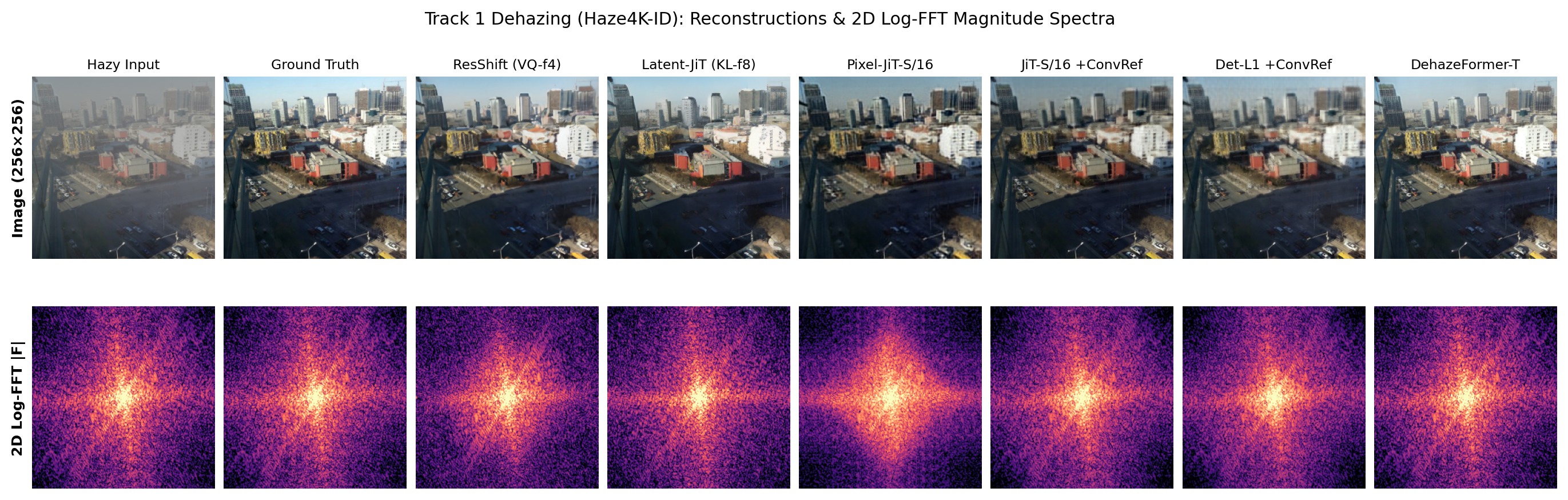}
\caption{Visual reconstructions and 2D log-FFT magnitude spectra on Haze4K-ID ($256{\times}256$). Pure Pixel-JiT-S/16 shows corner high-frequency attenuation, and Det-L1+ConvRef exhibits faint grid harmonics; JiT-S/16+ConvRef reduces high-frequency spectral attenuation and periodic harmonics without a VAE.}
\label{fig:fig3}
\end{figure*}

\paragraph{Isolated Effect of +ConvRef}
Appending the $2.6\text{k}$-parameter residual head fixes that patch-decoding artifact without bringing back a VAE. On the matched $n{=}100$ \texttt{seed0} \texttt{Haze4K-ID} subset (\hyperref[supp:note_s1]{Supplementary Note~S1}), \texttt{+ConvRef} lifts PSNR from $24.78$ to $25.75\,$dB ($+0.97\,$dB), lifts SSIM from $0.9030$ to $0.9582$, and cuts both LPIPS and \texttt{rPSD-High} by $71\%$ ($0.4963 \to 0.1424$). Across all $1{,}000$ \texttt{Haze4K-ID} images ($3$ seeds), 4-step \texttt{Pixel-JiT-S/16+ConvRef} reaches $26.72\,$dB, $0.9507$ SSIM (above both clean-image frozen autoencoders), and $0.1196$ \texttt{rPSD-High} (below ResShift's $0.2289$). On real cameras, it lowers \texttt{PatchSeam} from $0.235$ to $0.163$ while running $4.0\times$--$4.3\times$ faster than ResShift in isolated $256^2$ timing ($44.6$ vs.\ $178.1\,$ms \texttt{bf16} / $190.2\,$ms FP32). In the 2D log-FFT spectra of Fig.~\ref{fig:fig3}, pure \texttt{Pixel-JiT-S/16} dims toward the high-frequency corners and \texttt{Det-L1+ConvRef} leaves faint periodic spots, whereas \texttt{JiT-S/16+ConvRef} restores high-frequency energy cleanly without a VAE. Training wall-clock curves on \texttt{Haze4K-ID} show the same efficiency gap (Fig.~\ref{fig:fig2}C; \hyperref[supp:note_s1]{Supplementary Note~S1}): \texttt{Pixel-JiT-S/16+ConvRef} reaches $0.0448$ validation GME in $17.3\,$min ($0.0348$ in $73.5\,$min), whereas frozen-VAE models take $97.8$--$175.3\,$min to finish at $0.0835$ (\texttt{ResShift}) and $0.1024$--$0.1117$ (\texttt{Latent-JiT}).

\subsection{Real-Camera Transfer: Multi-Seed Controls, Bootstrap CIs, and Baselines}
\label{sec:res_ood}

High accuracy on synthetic haze does not guarantee reliable recovery on real fog photographs. Table~\ref{tab:track1_dehazing} (right) summarizes the four-dataset real-camera macro-average at $256{\times}256$, while complete per-dataset 3-seed tables, cross-domain synthetic SOTS scores, and $10{,}000$-resample paired bootstrap confidence intervals are compiled in Tables~\ref{tab:supp_multiseed_real}, \ref{tab:supp_sots}, and~\ref{tab:supp_boot}.

\paragraph{Flow Matching vs.\ Identical Deterministic L1 Regression}
On synthetic datasets, deterministic \texttt{Det-L1+ConvRef} leads 4-step \texttt{JiT+ConvRef} in PSNR by $+0.25\,$dB on \texttt{Haze4K-ID}, $+3.85\,$dB on \texttt{SOTS-Indoor}, and $+0.69\,$dB on \texttt{SOTS-Outdoor} (Table~\ref{tab:supp_sots}). Under real physical fog, that ordering reverses across all four camera benchmarks (Table~\ref{tab:supp_multiseed_real}). Across $3$ seeds, 4-step \texttt{JiT+ConvRef} surpasses \texttt{Det-L1+ConvRef} on every reported metric, gaining $+0.36\,$dB in unweighted macro-average ($+0.10$ to $+0.69\,$dB per dataset; $+0.36\,$dB weighted over $185$ scenes), cutting inter-seed PSNR standard deviation roughly in half, and reducing FFT \texttt{PatchSeam} by $2.0\times$--$3.7\times$ ($0.163$ vs.\ $0.377$ macro-average). Single-step JiT matches L1's seam error on \texttt{Dense-Haze} ($0.847$ vs.\ $0.848$), confirming that multi-step flow integration drives the seam suppression. Scene-level paired bootstrap on \texttt{seed0} confirms the pooled gain across all $185$ real scenes ($+0.54\,$dB $[+0.30, +0.78]$, $p{<}10^{-4}$; $+0.0156$ SSIM), excluding zero on \texttt{O-HAZE}, \texttt{NH-HAZE}, and \texttt{Dense-Haze} and crossing zero only on the smaller \texttt{I-HAZE} split ($N{=}30$; Table~\ref{tab:supp_boot}); note that the \texttt{seed0} draw exceeds the 3-seed mean ($+0.54$ vs.\ $+0.36\,$dB), reflecting seed-to-seed variance especially in \texttt{Det-L1+ConvRef}.

\paragraph{Comparison Against Haze4K-Retrained DehazeFormer-T and BalancedDCP}
With $48\times$ fewer parameters ($0.69\text{M}$), \texttt{DehazeFormer-T} dominates synthetic splits ($28.20\,$dB on \texttt{Haze4K-ID}). On real cameras at $256{\times}256$, 4-step \texttt{JiT+ConvRef} surpasses \texttt{DehazeFormer-T} in 3-seed PSNR and $\Delta E_{00}$ on all four datasets ($+0.58\,$dB macro-average; pooled \texttt{seed0} bootstrap $+0.61\,$dB, $p{<}10^{-4}$, statistically tied on \texttt{I-HAZE}), whereas \texttt{DehazeFormer-T} keeps lower LPIPS and \texttt{PatchSeam} on all four sets and slightly higher SSIM on three of four sets (pooled $\Delta\mathrm{SSIM} = -0.0054$, $p{=}0.102$; significant on \texttt{Dense-Haze} alone). On \texttt{NH-HAZE}, none of the Table~\ref{tab:supp_multiseed_real} learned models lowers $\Delta E_{00}$ below the hazy input ($21.80$ vs.\ $21.83$ JiT).

The training-free physical prior \texttt{BalancedDCP} ($0.9\,$ms) sets a strong upper boundary at $256{\times}256$, achieving the highest real macro-average ($14.98\,$dB PSNR, $0.6251$ SSIM) and beating every learned model across all four primary metrics on the three outdoor and dense fog sets (\texttt{O-HAZE}, \texttt{NH-HAZE}, \texttt{Dense-Haze}), while \texttt{JiT+ConvRef} leads on indoor \texttt{I-HAZE} ($17.03$ vs.\ $16.51\,$dB) and synthetic \texttt{Haze4K-ID} ($+6.39\,$dB).

\subsection{High-Resolution Camera Scaling (\texorpdfstring{$512{\times}512$}{512x512} and Native \texorpdfstring{$1600{\times}1200$}{1600x1200})}
\label{sec:res_highres}

\begin{figure*}[htbp]
\centering
\includegraphics[width=\textwidth]{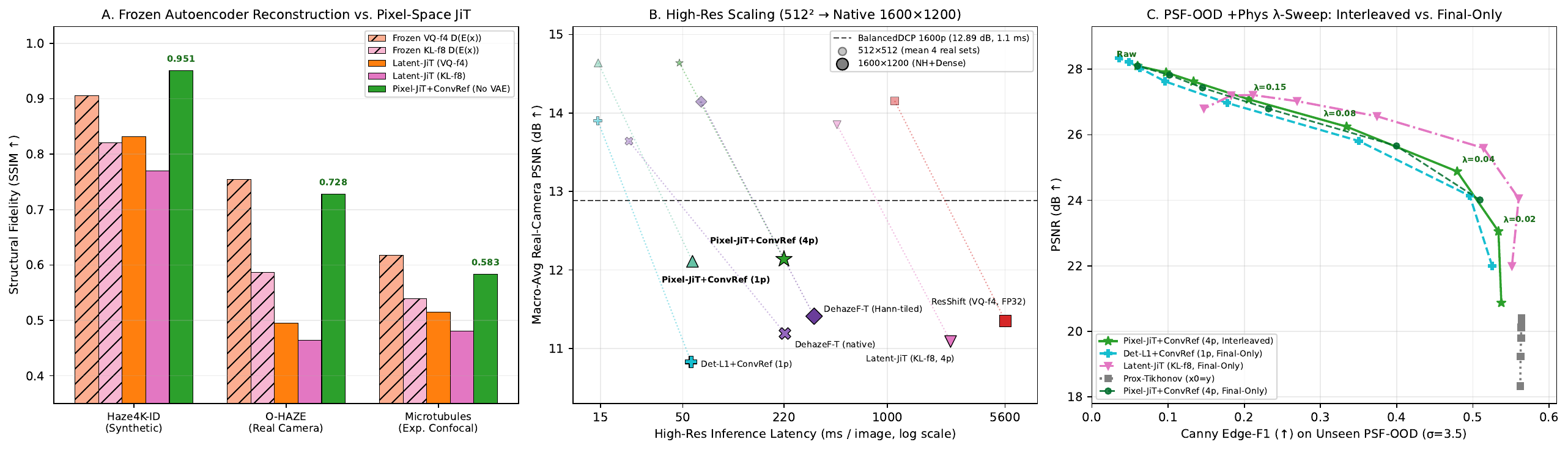}
\caption{Autoencoder fidelity, megapixel scaling, and proximal regularization controls. \textbf{(A)} Clean-image reconstruction $D(E(x))$ of frozen VQ-$f4$ and KL-$f8$ autoencoders and matched Latent-JiT models vs.\ pixel-space JiT+ConvRef across synthetic dehazing, real O-HAZE, and experimental confocal microtubules. \textbf{(B)} High-resolution real-camera scaling from $512{\times}512$ (faded markers) to native $1600{\times}1200$ (solid markers), including both native and Hann-tiled DehazeFormer-T and the BalancedDCP reference ($12.89\,$dB). \textbf{(C)} Track 2B PSF-OOD ($\sigma{=}3.5$) $\lambda$-sweep contrasting Interleaved vs.\ Final-Only pixel-space proximal updates.}
\label{fig:fig5}
\end{figure*}

\begin{figure*}[htbp]
\centering
\includegraphics[width=\textwidth]{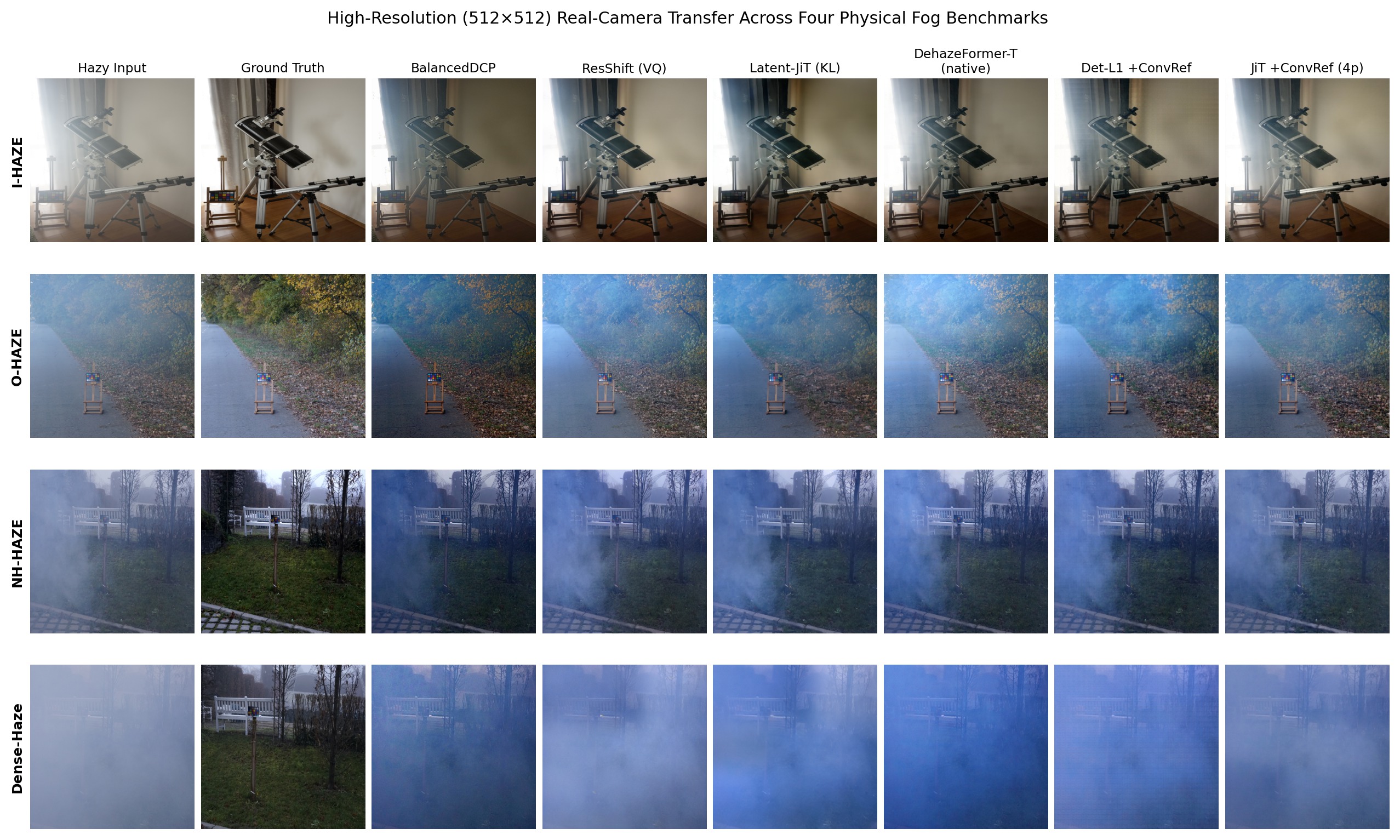}
\caption{High-resolution ($512{\times}512$) real-camera transfer across all four physical fog benchmarks (\texttt{I-HAZE} displayed upright after $90^\circ$ EXIF correction; all models ran on identical raw arrays). Notice the faint $16{\times}16$ block grid on Det-L1+ConvRef (I-HAZE wall and Dense-Haze), the blue chromatic shift of native Haze4K-retrained DehazeFormer-T on outdoor/dense fog, the strong contrast recovery of BalancedDCP, and the seamless Hann-tiled output of Pixel-JiT+ConvRef (4p).}
\label{fig:fig6}
\end{figure*}

The practical penalty of a frozen autoencoder grows steeply as image resolution increases from small crops to megapixel photographs. Table~\ref{tab:track1_highres}, Fig.~\ref{fig:fig5}B, and Fig.~\ref{fig:fig6} measure both runtime and restoration quality at $512{\times}512$ across all $185$ real scenes and at native $1600{\times}1200$ ($1.92\,$MP) across all $110$ \texttt{NH-HAZE} and \texttt{Dense-Haze} scenes.

\begin{table*}[htbp]
\centering
\caption{High-resolution real-camera scaling on $1{\times}$ RTX 5060 Ti (\texttt{seed0} checkpoints): $512{\times}512$ macro-average across all 4 real benchmarks ($N{=}185$) and native $1600{\times}1200$ ($1.92\,$MP, NH-HAZE \& Dense-Haze, $N{=}110$). Both native and matched Hann-tiled DehazeFormer-T controls are reported. Bold marks best learned model.}
\label{tab:track1_highres}
\scriptsize
\setlength{\tabcolsep}{3.5pt}
\resizebox{\textwidth}{!}{%
\begin{tabular}{lccccccc}
\toprule
Method & 512 PSNR$\uparrow$ & 512 SSIM$\uparrow$ & 512 $\Delta E_{00}\downarrow$ & 512 ms$\downarrow$ & 1600p NH PSNR/SSIM/$\Delta E$ & 1600p Dense PSNR/SSIM/$\Delta E$ & 1600p ms$\downarrow$ \\
\midrule
Input (Hazy) & 12.36 & 0.5297 & 20.98 & 0.0 & 11.40 / 0.433 / 22.42 & 9.58 / 0.402 / 28.52 & 0.0 \\
Frozen VQ-$f4$ $D(E(x))$ (tiled, bf16, tb=9/16)$^\ddagger$ & 28.43 & 0.8380 & 3.39 & 523.5 & 26.82 / 0.849 / 3.66 & 32.02 / 0.902 / 2.39 & 2797.1 \\
Frozen KL-$f8$ $D(E(x))$ (tiled, bf16, tb=9/16)$^\ddagger$ & 25.81 & 0.6985 & 3.97 & 431.0 & 23.67 / 0.657 / 4.61 & 29.00 / 0.784 / 2.87 & 2323.6 \\
BalancedDCP (physical prior) & 14.76 & 0.6234 & 18.23 & 0.9 & 12.90 / 0.501 / 22.23 & 12.87 / 0.435 / 22.07 & 1.1 \\
\midrule
ResShift (VQ-VAE, 4p, Hann-tiled)$^\ddagger$ & 14.15 & 0.5424 & 19.43 & 1111.7 / 697.7 & 11.87 / 0.452 / 23.37 & 10.83 / 0.423 / 26.82 & 5615.1 / 3630.0 \\
Latent-JiT-KL (KL-VAE, 4p, Hann-tiled, bf16, tb=9/16) & 13.85 & 0.4856 & 20.28 & 477.7 & 11.63 / 0.393 / 24.56 & 10.55 / 0.413 / 28.01 & 2518.8 \\
DehazeFormer-T (Haze4K, native, bf16) & 13.64 & 0.6075 & 20.15 & 22.7 & 11.72 / 0.502 / 23.71 & 10.66 / 0.427 / 27.53 & 222.8 \\
DehazeFormer-T (Haze4K, Hann-tiled, bf16, tb=8) & 14.14 & \textbf{0.6223} & 19.64 & 65.4 & 12.03 / \textbf{0.520} / 23.52 & 10.80 / 0.429 / 27.25 & 341.6 \\
Det-L1+ConvRef (1p, Hann-tiled, bf16, tb=9/16) & 13.90 & 0.5915 & 20.26 & \textbf{14.4} & 11.39 / 0.486 / 24.84 & 10.27 / 0.412 / 28.58 & \textbf{56.4} \\
Pixel-JiT+ConvRef (1p, Hann-tiled, bf16, tb=9/16) & \textbf{14.64} & 0.6062 & 18.52 & 14.5 & 12.44 / 0.498 / 22.74 & 11.78 / 0.439 / 24.69 & 57.6 \\
Pixel-JiT+ConvRef (4p, Hann-tiled, bf16, tb=9/16) & \textbf{14.64} & 0.6107 & \textbf{18.40} & 47.5 & \textbf{12.46} / 0.503 / \textbf{22.57} & \textbf{11.82} / \textbf{0.443} / \textbf{24.35} & 219.7 \\
\bottomrule
\multicolumn{8}{l}{\scriptsize $^\ddagger$All Table~\ref{tab:track1_highres} runtimes use the same tiled evaluation harness on $1{\times}$ RTX 5060 Ti. ResShift quality is evaluated in default FP32 (\texttt{tb=4}); latencies show FP32 \texttt{tb=4} /}\\
\multicolumn{8}{l}{\scriptsize \phantom{$^\ddagger$}matched \texttt{autocast(bfloat16)} \texttt{tb=9,16} (peak $6.15\,$GB VRAM; \texttt{bf16} parity within $0.01\,$dB on native $1600\text{p}$ NH-HAZE; per-module profiling in \hyperref[supp:note_s1]{Supplementary Note~S1}).}\\
\end{tabular}%
}
\end{table*}

\paragraph{Autoencoder Throughput Bottleneck at Megapixel Scale}
At native $1600{\times}1200$ resolution, the frozen autoencoders dominate total runtime even when every model runs under the same PyTorch \texttt{autocast(bfloat16)} context and matched tile batch size (\texttt{tb=16}). Under matched \texttt{bfloat16} and \texttt{tb=16} ($6.15\,$GB peak VRAM; FP32 parity within $0.01\,$dB PSNR, per-module profiling in \hyperref[supp:note_s1]{Supplementary Note~S1}), passing a clean image through frozen \texttt{VQ-f4} alone takes $2{,}797\,$ms, or $77\%$ of matched ResShift's $3{,}630\,$ms runtime ($70\%$ in default FP32 \texttt{tb=4}). Likewise, frozen \texttt{KL-f8} alone takes $2{,}324\,$ms ($92\%$ of \texttt{Latent-JiT KL}'s $2{,}519\,$ms runtime, and $90\%$ at $512^2$) while still degrading clean \texttt{NH-HAZE} foliage to $0.657$ SSIM.

Removing the autoencoder eliminates that bottleneck. Hann-tiled 4-step \texttt{Pixel-JiT+ConvRef} (\texttt{bfloat16}, \texttt{tb=16}) processes a $1600{\times}1200$ photograph in $219.7\,$ms ($\approx 4.5\,$FPS)---$16.5\times$ faster than matched-\texttt{bfloat16} ResShift ($25.6\times$ faster than default FP32 ResShift) and $11.5\times$ faster than \texttt{Latent-JiT KL}. Single-step \texttt{Pixel-JiT+ConvRef} finishes in $57.6\,$ms ($17.4\,$FPS), and 4-step $512{\times}512$ inference reaches $47.5\,$ms ($21.1\,$FPS; $14.7\times$ faster than matched ResShift).

\paragraph{Matched Tiling Control for DehazeFormer-T and Visual Comparison}
Running \texttt{DehazeFormer-T} with identical $256{\times}256$ Hann tiling (batched at \texttt{tb=8} to fit VRAM) improves its PSNR over native full-frame inference ($+0.50\,$dB at $512^2$, $+0.30\,$dB on $1600\text{p}$ \texttt{NH-HAZE}, $+0.14\,$dB on \texttt{Dense-Haze}), confirming that fixed attention-window scale hurts full-frame extrapolation. Even under Hann tiling, 4-step \texttt{Pixel-JiT+ConvRef} (\texttt{seed0}, \texttt{tb=9/16}) achieves higher PSNR ($+0.43\,$dB on \texttt{NH-HAZE}, $+1.03\,$dB on \texttt{Dense-Haze}, both $p{<}10^{-4}$; Table~\ref{tab:supp_boot}) and lower $\Delta E_{00}$ while running $1.38\times$--$1.55\times$ faster, whereas Hann-tiled \texttt{DehazeFormer-T} retains higher SSIM at $512^2$ ($0.622$ vs.\ $0.611$) and on $1600\text{p}$ \texttt{NH-HAZE} ($0.520$ vs.\ $0.503$). Against single-seed \texttt{Det-L1+ConvRef}, 4-step \texttt{JiT+ConvRef} gains $+1.06\,$dB on \texttt{NH-HAZE} and $+1.55\,$dB on \texttt{Dense-Haze} ($p{<}10^{-4}$).

Fig.~\ref{fig:fig6} shows these differences directly on real $512{\times}512$ scenes: \texttt{Det-L1+ConvRef} leaves a faint $16{\times}16$ block grid on flat walls and dense fog, native \texttt{DehazeFormer-T} introduces a cool blue cast outdoors, and \texttt{Pixel-JiT+ConvRef (4p)} removes the grid smoothly with neutral colors. \texttt{BalancedDCP} ($1.1\,$ms) still leads Table~\ref{tab:track1_highres} in PSNR and $\Delta E_{00}$ on both $1600\text{p}$ benchmarks and across all $512^2$ macro-averages, while 4-step \texttt{Pixel-JiT+ConvRef} slightly edges \texttt{BalancedDCP} in $1600\text{p}$ SSIM ($0.503$/$0.443$ vs.\ $0.501$/$0.435$).

\subsection{Track 2A \& 2C: Simulated-Widefield to Experimental-Confocal Microscopy}
\label{sec:res_t2a}

\begin{figure*}[htbp]
\centering
\includegraphics[width=\textwidth]{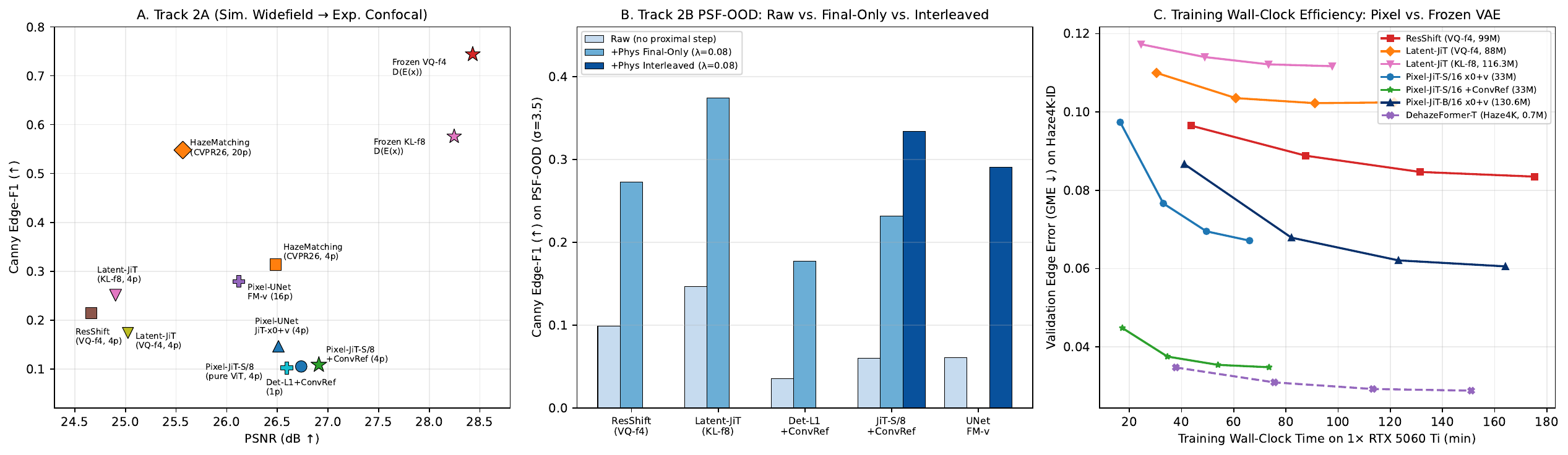}
\caption{Track 2 Microscopy and Training Wall-Clock Efficiency. \textbf{(A)} PSNR vs.\ Canny Edge-F1 dissociation on Track 2A (simulated widefield $\to$ experimental confocal microtubules). \textbf{(B)} Track 2B PSF-OOD ($\sigma{=}3.5$, $\lambda{=}0.08$) mechanism decomposition contrasting Raw, Final-Only, and Interleaved +Phys projection. \textbf{(C)} Training convergence on Haze4K-ID ($1{\times}$ RTX 5060 Ti): pixel-space Transformers reach lower validation GME much faster than frozen-VAE models.}
\label{fig:fig2}
\end{figure*}

Fluorescence microscopy tests pixel-space restoration under a band-limited optical blur rather than contrast attenuation. On the \texttt{microtubule} benchmark ($80$ tiles from $5$ confocal fields; Table~\ref{tab:track2_all}, left, and Fig.~\ref{fig:fig2}A), the same prediction-target behavior repeats: $\epsilon$- and $v$-prediction collapse on the bottlenecked pixel ViT ($5.57$ and $10.13\,$dB; Table~\ref{tab:supp_micro}), whereas $x_0{+}v$-loss converges cleanly ($26.74\,$dB). Even on clean confocal targets, both frozen autoencoders lose fine filament structure (\texttt{VQ-f4} $D(E(x))$: $28.43\,$dB and $0.617$ SSIM; \texttt{KL-f8} $D(E(x))$: $28.25\,$dB and $0.539$ SSIM), and both latent diffusion families trail pixel-space restoration by $1.9$--$2.2\,$dB ($24.66$--$25.02\,$dB vs.\ $26.91\,$dB).

\begin{table*}[htbp]
\centering
\caption{Track 2 Fluorescence Microscopy ($128{\times}128$, $1{\times}$ RTX 5060 Ti, $1$ seed): Track 2A (\texttt{microtubule}: simulated widefield $\to$ experimental confocal, $80$ tiles from $5$ fields) and Track 2B (\texttt{PSF-OOD}: simulated Gaussian blur $\sigma{=}3.5$ with $\alpha{=}50, \sigma_r{=}0.025$ on $80$ confocal tiles; observed reference forward residual $\mathrm{PhysRes} = 0.2372$). For +Phys ($\lambda{=}0.08$), latent and 1-step models use final-only projection while multi-step pixel models use interleaved projection (exact mechanism split in Table~\ref{tab:airy_mech}). Bold marks best learned model per column; $^*$Track~2B \texttt{Pixel-UNet FM-$v$} is shown at 4p (at 16p it yields Raw $27.32/0.481$, EF1 $0.2099$, and +Phys $25.02/0.392$, EF1 $0.5450$).}
\label{tab:track2_all}
\scriptsize
\setlength{\tabcolsep}{3.1pt}
\resizebox{\textwidth}{!}{%
\begin{tabular}{lcccccccccc}
\toprule
 & \multicolumn{4}{c}{Track 2A: Microtubules ($80$ tiles / $5$ fields)} & \multicolumn{6}{c}{Track 2B: Gaussian PSF-OOD ($\sigma{=}3.5$, $80$ tiles)} \\
\cmidrule(lr){2-5} \cmidrule(lr){6-11}
Method (NFE) & PSNR$\uparrow$ & SSIM$\uparrow$ & LPIPS$\downarrow$ & Edge-F1$\uparrow$ & Raw PSNR/SSIM & Raw EF1 & Raw PRes & +Phys PSNR/SSIM & +Phys EF1$\uparrow$ & +Phys PRes \\
\midrule
Input / Prox-Tikhonov ($\hat{x}_0{=}y$, $0.08$) & 23.52 & 0.4755 & 0.2189 & 0.1994 & 20.12 / 0.148 & 0.5635 & 0.2340 & -- & -- & -- \\
Frozen VQ-$f4$ $D(E(x))$ (clean GT) & 28.43 & 0.6171 & 0.0595 & 0.7441 & 28.43 / 0.617 & 0.7441 & 0.2379 & -- & -- & -- \\
Frozen KL-$f8$ $D(E(x))$ (clean GT) & 28.25 & 0.5390 & 0.0707 & 0.5758 & 28.25 / 0.539 & 0.5758 & 0.2382 & -- & -- & -- \\
\midrule
HazeMatching CVPR26 (4p) & 26.48 & 0.5465 & 0.2446 & 0.3134 & -- & -- & -- & -- & -- & -- \\
HazeMatching CVPR26 (20p) & 25.57 & 0.4747 & \textbf{0.1315} & \textbf{0.5480} & -- & -- & -- & -- & -- & -- \\
ResShift (VQ-VAE, 4p) & 24.66 & 0.5359 & 0.2441 & 0.2145 & 27.66 / 0.497 & 0.0991 & 0.2380 & 26.90 / 0.470 & 0.2726 & 0.2344 \\
Latent-JiT (VQ-VAE $f{=}4$, 4p) & 25.02 & 0.5148 & 0.2191 & 0.1736 & 27.30 / 0.474 & 0.0699 & 0.2392 & \textbf{26.99} / 0.468 & 0.2512 & 0.2345 \\
Latent-JiT (KL-VAE $f{=}8$, 4p) & 24.90 & 0.4806 & 0.1765 & 0.2508 & 26.80 / 0.436 & 0.1469 & 0.2391 & 26.57 / 0.439 & \textbf{0.3743} & 0.2346 \\
\midrule
Pixel-JiT-S/8 Det-L1+ConvRef (1p) & 26.59 & \textbf{0.5839} & 0.6190 & 0.1019 & \textbf{28.34} / \textbf{0.535} & 0.0353 & 0.2360 & 26.97 / \textbf{0.484} & 0.1775 & 0.2342 \\
Pixel-JiT-S/8 $x_0{+}v$ (4p) & 26.74 & 0.5776 & 0.6595 & 0.1050 & 28.15 / 0.528 & 0.0569 & 0.2360 & 26.39 / 0.461 & 0.2976 & 0.2341 \\
Pixel-JiT-S/8 $x_0{+}v$+ConvRef (4p) & \textbf{26.91} & 0.5832 & 0.5554 & 0.1084 & 28.10 / 0.524 & 0.0599 & 0.2360 & 26.25 / 0.453 & 0.3343 & 0.2340 \\
Pixel-UNet JiT-$x_0{+}v$ (4p) & 26.51 & 0.5795 & 0.5180 & 0.1463 & 27.92 / 0.524 & 0.0523 & 0.2377 & 26.52 / 0.466 & 0.2932 & 0.2341 \\
Pixel-UNet FM-$v$ (16p / 4p$^*$) & 26.12 & 0.5500 & 0.2423 & 0.2790 & 28.02 / 0.524 & 0.0609 & 0.2372 & 26.56 / 0.466 & 0.2907 & 0.2341 \\
\bottomrule
\end{tabular}%
}
\end{table*}

\begin{figure*}[htbp]
\centering
\includegraphics[width=\textwidth]{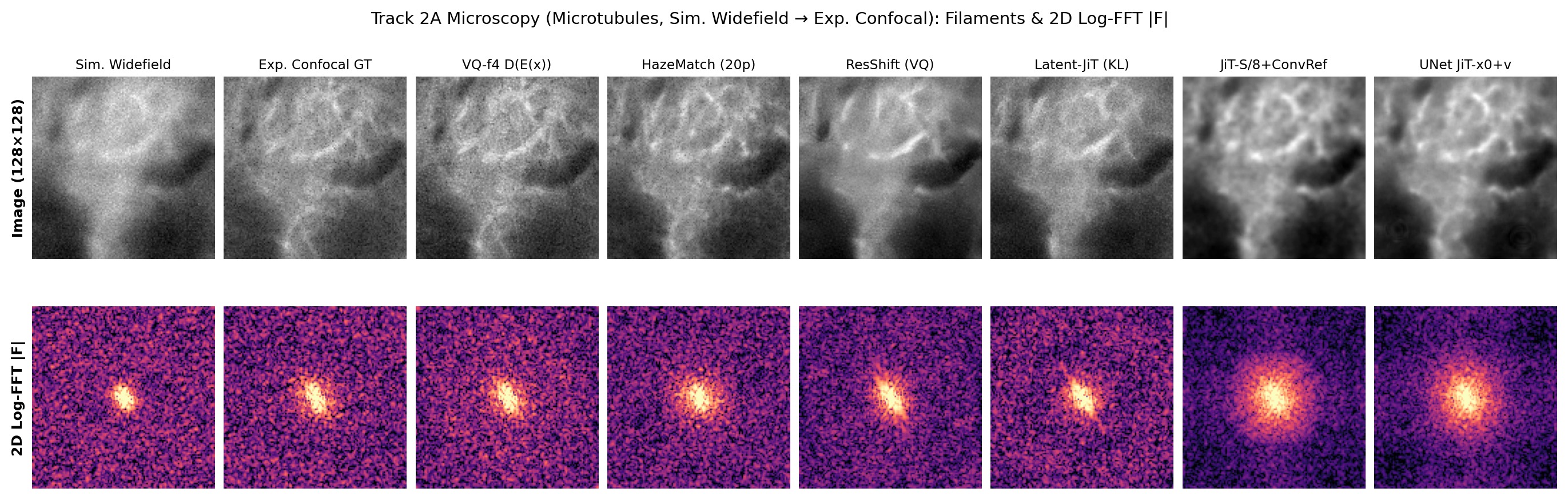}
\caption{Reconstructions and 2D log-FFT magnitude spectra on Track 2A microtubules (simulated widefield $\to$ experimental confocal, $128{\times}128$). Experimental confocal targets and 20-step HazeMatching retain a broadband shot-noise floor across outer spatial frequencies, whereas Pixel-JiT+ConvRef and Pixel-UNet JiT-$x_0{+}v$ output smoother, denoised filament structures with higher PSNR/SSIM.}
\label{fig:fig4}
\end{figure*}

Unlike atmospheric dehazing, appending \texttt{+ConvRef} ($0.9\text{k}$ parameters) changes microscopy scores by a smaller margin, lifting PSNR from $26.74$ to $26.91\,$dB and lowering LPIPS from $0.660$ to $0.555$, while beating the matched \texttt{Det-L1+ConvRef} control by $+0.32\,$dB PSNR and $-0.064$ LPIPS. Two physical effects explain this behavior and can be seen directly in Fig.~\ref{fig:fig4}. First, because the widefield PSF strongly suppresses high spatial frequencies in $y$, the local $3{\times}3$ skip path has little sharp filament detail to copy from the degraded input. Second, experimental confocal targets carry broadband Poisson photon shot noise across the outer spatial frequencies of the 2D log-FFT spectrum (Fig.~\ref{fig:fig4}, second column). Following the perception--distortion trade-off~\cite{blau2018perception}, \texttt{Pixel-JiT+ConvRef} ($26.91\,$dB, $0.5832$ SSIM) and \texttt{Pixel-UNet JiT-}$x_0{+}v$ ($26.51\,$dB) act as clean denoisers that score highest in PSNR and SSIM, whereas multi-step velocity-predicting convolutional models without a patch bottleneck---\texttt{HazeMatching} at $20$ steps ($0.1315$ LPIPS, $0.5480$ Edge-F1) and \texttt{Pixel-UNet FM-}$v$ at $16$ steps ($0.2423$ LPIPS, $0.2790$ Edge-F1)---synthesize stochastic speckle matching raw confocal texture at a $0.8$--$1.3\,$dB PSNR cost.

The same separation repeats on Track 2C \texttt{zebrafish} ($192$ tiles from $3$ fields; Table~\ref{tab:supp_micro}): single-step \texttt{Pixel-JiT+ConvRef} achieves the highest SSIM ($0.7476$) and lowest GME ($0.0752$) while \texttt{Pixel-UNet JiT-}$x_0{+}v$ leads PSNR ($25.41\,$dB), whereas 20-step \texttt{HazeMatching} ($0.1350$ LPIPS, $0.7049$ Edge-F1) and 16-step \texttt{Pixel-UNet FM-}$v$ again trade PSNR for closer confocal texture.

\subsection{Track 2B: Mechanism Ablation and Circular-Pupil Abbe/Airy Diffraction}
\label{sec:res_airy}

\begin{figure*}[htbp]
\centering
\includegraphics[width=\textwidth]{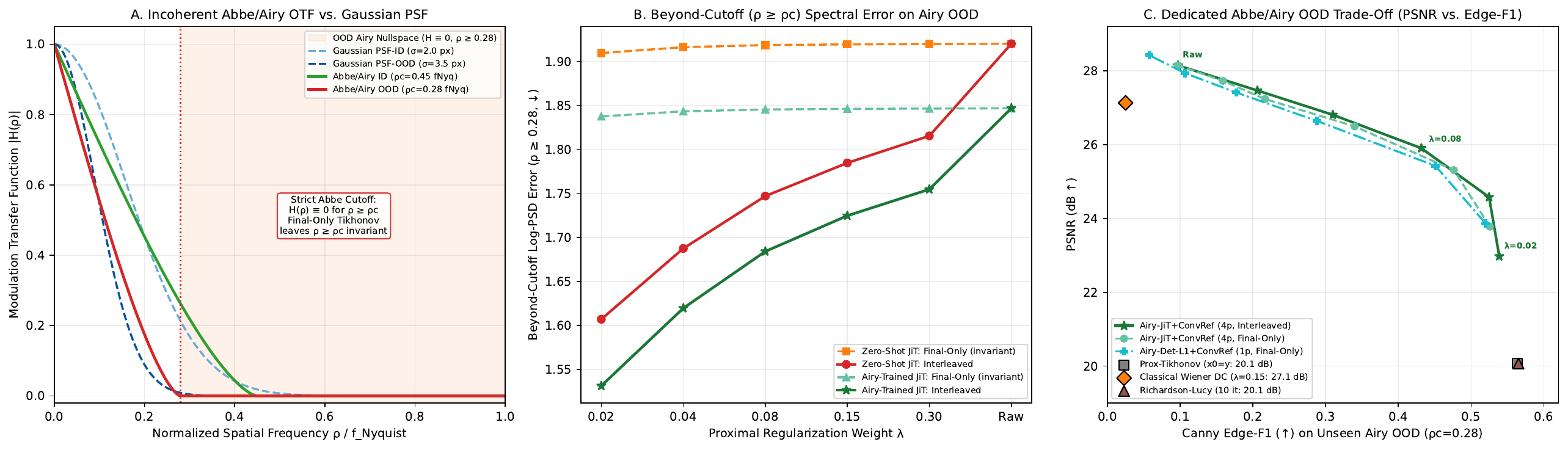}
\caption{Fourier-optics analysis under simulated circular-pupil incoherent Abbe/Airy diffraction. \textbf{(A)} Analytical modulation transfer functions comparing Gaussian PSFs ($\sigma{=}2.0, 3.5$) against circular-pupil Abbe/Airy OTFs ($\rho_c{=}0.45$ ID, $\rho_c{=}0.28$ OOD, with strict nullspace $H_{\mathrm{Airy}}(\rho){\equiv}0$ for $\rho{\ge}\rho_c$). \textbf{(B)} Out-of-band ($\rho{\ge}0.28$) radial log-PSD error vs.\ $\lambda$: Final-Only Tikhonov projection is nearly flat (matching the algebraic invariance of the Fourier step prior to clipping), whereas Interleaved pixel-space updates reduce out-of-band radial PSD error by $0.09$--$0.32$ decades across $\lambda \in [0.02, 0.30]$ ($0.16$--$0.32$ decades for $\lambda \le 0.08$) for both zero-shot and Airy-trained JiT. \textbf{(C)} Dedicated Airy-OOD PSNR vs.\ Edge-F1 trade-off.}
\label{fig:fig7}
\end{figure*}

When the shift-invariant PSF is known, pixel-space restoration allows closed-form Fourier updates during sampling. To test what interleaving actually changes, Table~\ref{tab:track2_all} (right), Table~\ref{tab:airy_mech}, Fig.~\ref{fig:fig2}B, and Fig.~\ref{fig:fig5}C compare \texttt{Raw}, \texttt{Final-Only}, and \texttt{Interleaved} proximal updates on the exact same checkpoints, initial noise seeds, and noisy measurements under both Gaussian blur (\texttt{PSF-ID} in Table~\ref{tab:supp_micro}; unseen \texttt{PSF-OOD} $\sigma{=}3.5$) and circular-pupil Abbe/Airy diffraction (Eq.~\eqref{eq:airy_otf}, MTFs in Fig.~\ref{fig:fig7}A; unseen \texttt{Airy-OOD} $\rho_c{=}0.28$). Expanded $\lambda$ mechanism ablations ($\lambda \in \{0.30, 0.08, 0.04, 0.02\}$), 9-point Wiener-FFT sweeps, and 6-point Richardson--Lucy sweeps appear in Tables~\ref{tab:supp_airy_full}--\ref{tab:supp_classical_sweeps}.

\begin{table*}[htbp]
\centering
\caption{Fourier-optics mechanism ablation on unseen \texttt{PSF-OOD} ($\sigma{=}3.5$, observed reference $\mathrm{PhysRes}{=}0.2372$) and circular-pupil \texttt{Airy-OOD} ($\rho_c{=}0.28$, observed reference $\mathrm{PhysRes}{=}0.2381$, $H_{\mathrm{Airy}}(\rho){\equiv}0$ for $\rho{\ge}0.28$; $N{=}80$ confocal tiles). \textbf{InB}/\textbf{OutB} measure radial $\log_{10}$-PSD error and $\mathbf{FRC}_{\mathbf{in}}$/$\mathbf{FRC}_{\mathbf{out}}$ measure phase-sensitive complex Fourier Ring Correlation strictly below vs.\ at/above $\rho_c$ ($\rho_{\mathrm{split}}{=}0.35$ for Gaussian). Expanded $\lambda$ mechanism ablations and complete classical hyperparameter sweeps appear in Tables~\ref{tab:supp_airy_full}--\ref{tab:supp_classical_sweeps}. Bold marks best \emph{neural} fidelity/spectral value per column on Airy-OOD.}
\label{tab:airy_mech}
\scriptsize
\setlength{\tabcolsep}{3.0pt}
\resizebox{\textwidth}{!}{%
\begin{tabular}{llccccccccc}
\toprule
Condition & Model \& Projection Mode ($\lambda$) & PSNR$\uparrow$ & SSIM$\uparrow$ & LPIPS$\downarrow$ & Edge-F1$\uparrow$ & PhysRes & InB$\downarrow$ & OutB$\downarrow$ & $\mathrm{FRC}_{\mathrm{in}}\uparrow$ & $\mathrm{FRC}_{\mathrm{out}}$ \\
\midrule
\multirow{5}{*}{\shortstack[l]{Gaussian\\PSF-OOD\\($\sigma{=}3.5$)}}
 & Classical Wiener-FFT (DC, best PSNR $0.15$) & 27.30 & 0.5186 & 0.7973 & 0.0122 & 0.2378 & 0.902 & 5.916 & 0.3563 & $-0.0018$ \\
 & JiT-S/8+ConvRef (4p, Raw) & 28.10 & 0.5244 & 0.5555 & 0.0599 & 0.2360 & 0.371 & 2.049 & 0.3731 & $0.0007$ \\
 & JiT-S/8+ConvRef (4p, Final-Only, $0.08$) & 26.80 & 0.4750 & 0.7377 & 0.2319 & 0.2342 & 0.323 & 2.046 & 0.3622 & $0.0007$ \\
 & JiT-S/8+ConvRef (4p, Interleaved, $0.08$) & 26.25 & 0.4531 & 0.7500 & 0.3343 & 0.2340 & 0.342 & 1.915 & 0.3615 & $-0.0006$ \\
 & Latent-JiT KL (4p, Final-Only, $0.08$) & 26.57 & 0.4387 & 0.2908 & 0.3743 & 0.2346 & 0.313 & 0.397 & 0.3563 & $0.0012$ \\
\midrule
\multirow{13}{*}{\shortstack[l]{Abbe/Airy\\OOD\\($\rho_c{=}0.28$,\\$H{\equiv}0$ for\\$\rho{\ge}0.28$)}}
 & Input (Degraded) & 20.41 & 0.1438 & 0.5771 & 0.5632 & 0.2376 & 0.250 & 0.877 & 0.4812 & $-0.0023$ \\
 & Classical Wiener-FFT (DC, best PSNR $0.15$) & 27.13 & 0.5142 & 0.7806 & 0.0251 & 0.2384 & 0.280 & 5.773 & 0.4832 & $0.0013$ \\
 & Richardson--Lucy ($10$ it) & 20.07 & 0.1554 & 0.5208 & 0.5650 & 0.2339 & 0.466 & 0.874 & 0.4830 & $-0.0022$ \\
 \cmidrule(lr){2-11}
 & Zero-Shot Gauss-JiT (4p, Raw) & 28.03 & 0.5289 & \textbf{0.5531} & 0.0560 & 0.2376 & 0.303 & 1.920 & \textbf{0.5070} & $0.0026$ \\
 & Zero-Shot Gauss-JiT (4p, Final-Only, $0.08$) & 26.61 & 0.4662 & 0.7486 & 0.3038 & 0.2343 & 0.316 & 1.919 & 0.4913 & $0.0027$ \\
 & Zero-Shot Gauss-JiT (4p, Interleaved, $0.08$) & 26.04 & 0.4427 & 0.7581 & 0.4092 & 0.2341 & 0.382 & 1.747 & 0.4894 & $0.0028$ \\
 \cmidrule(lr){2-11}
 & Airy-JiT+ConvRef (4p, Raw) & 28.15 & 0.5306 & 0.5594 & 0.0970 & 0.2364 & 0.206 & 1.847 & 0.5065 & $0.0025$ \\
 & Airy-JiT+ConvRef (4p, Final-Only, $0.30$) & 27.73 & 0.5177 & 0.6511 & 0.1589 & 0.2352 & \textbf{0.155} & 1.846 & 0.5038 & $0.0026$ \\
 & Airy-JiT+ConvRef (4p, Final-Only, $0.08$) & 26.50 & 0.4622 & 0.7447 & 0.3400 & 0.2343 & 0.330 & 1.845 & 0.4923 & $0.0026$ \\
 & Airy-JiT+ConvRef (4p, Interleaved, $0.08$) & 25.91 & 0.4380 & 0.7568 & 0.4315 & 0.2340 & 0.401 & 1.684 & 0.4898 & $0.0032$ \\
 & Airy-JiT+ConvRef (4p, Interleaved, $0.02$) & 22.97 & 0.3000 & 0.8523 & 0.5387 & 0.2331 & 0.697 & \textbf{1.531} & 0.4797 & $0.0050$ \\
 & Airy-Det-L1+ConvRef (1p, Raw) & \textbf{28.43} & \textbf{0.5419} & 0.6482 & 0.0577 & 0.2364 & 0.317 & 2.302 & -- & -- \\
 & Airy-Det-L1+ConvRef (1p, Final-Only, $0.08$) & 26.64 & 0.4692 & 0.7753 & 0.2882 & 0.2343 & 0.325 & 2.185 & 0.4939 & $0.0046$ \\
\bottomrule
\end{tabular}%
}
\end{table*}

\paragraph{Classical Baselines and the PSNR--Edge-F1 Trade-Off}
Under this low-SNR Poisson--Gaussian floor (degraded input $20.41\,$dB on \texttt{Airy-OOD}, $20.43\,$dB on \texttt{PSF-OOD}), unregularized Richardson--Lucy ($1$--$20$ iterations) and input-anchored \texttt{Prox-Tikhonov} remain near or below the degraded input ($19.69$--$20.45\,$dB) because iterative sharpening amplifies shot noise (Tables~\ref{tab:supp_airy_full}--\ref{tab:supp_classical_sweeps}). By contrast, DC-preserving \texttt{Classical Wiener-FFT} peaks in PSNR at $\lambda{=}0.15$ ($27.13\,$dB on \texttt{Airy-OOD}, $27.30\,$dB on \texttt{PSF-OOD}; \texttt{Airy-OOD} SSIM peaks at $0.5179$ for $\lambda{=}0.30$) while zeroing Fourier coefficients above $\rho_c$ prior to intensity clamping and Hann-windowed PSD estimation (\texttt{OutB} $5.77$--$5.92$; Section~\ref{sec:metrics}). Crucially, the noisy degraded input itself already reaches $0.563$ Edge-F1, close to Richardson--Lucy ($0.565$ across all iterations), while \texttt{Wiener-FFT} Edge-F1 drops monotonically from $0.535$ at $\lambda{=}0.005$ ($20.2\,$dB) to $0.025$ at its PSNR peak and $0.000$ for $\lambda \ge 0.6$ (Table~\ref{tab:supp_classical_sweeps}). Because experimental confocal targets carry broadband shot noise that triggers adaptive Canny edges, high Edge-F1 alone reflects high-frequency energy overlap---including shot noise---and must be interpreted jointly with PSNR, SSIM, and phase-sensitive \texttt{FRC}.

On \texttt{Airy-OOD}, raw \texttt{Airy-JiT+ConvRef} exceeds the degraded input by $+7.74\,$dB and improves over peak-PSNR DC-preserving \texttt{Classical Wiener-FFT} ($\lambda{=}0.15$) by $+1.02\,$dB in PSNR ($28.15$ vs.\ $27.13\,$dB; \texttt{PSF-OOD}: $28.10$ vs.\ $27.30\,$dB), along with higher SSIM ($0.531$ vs.\ $0.514$), lower LPIPS ($0.559$ vs.\ $0.781$), higher Edge-F1 ($0.097$ vs.\ $0.025$), lower spectral errors (\texttt{InB} $0.206$ vs.\ $0.280$; \texttt{OutB} $1.847$ vs.\ $5.773$), and higher $\mathrm{FRC}_{\mathrm{in}}$ ($0.5065$ vs.\ $0.4832$). Adding \texttt{+Phys} raises Edge-F1 along a $\lambda$-controlled curve: at $\lambda{=}0.08$ on \texttt{Airy-OOD}, interleaved \texttt{+Phys} boosts Edge-F1 from $0.097$ to $0.432$ at a $2.24\,$dB PSNR drop ($28.15 \to 25.91\,$dB) and higher LPIPS ($0.757$), because driving $\mathrm{PhysRes}$ below the true noisy observation residual ($0.233$--$0.234$ vs.\ $0.2381$) begins fitting passband shot noise. Consequently, at aggressive $\lambda \le 0.08$, peak DC-preserving Wiener-FFT beats \texttt{+Phys} neural rows in PSNR and SSIM, whereas conservative $\lambda{=}0.30$ improves \texttt{InB} over raw \texttt{Airy-JiT} ($0.155$ \texttt{Final-Only}) while staying above peak Wiener in PSNR ($27.73\,$dB), and interleaved \texttt{Airy-JiT} ($\lambda{=}0.08$) outperforms sharper Wiener ($\lambda{=}0.04$; Table~\ref{tab:supp_classical_sweeps}) in PSNR ($25.91$ vs.\ $25.73\,$dB), SSIM ($0.438$ vs.\ $0.426$), LPIPS ($0.757$ vs.\ $0.823$), Edge-F1 ($0.432$ vs.\ $0.369$), \texttt{OutB} ($1.684$ vs.\ $5.619$), and $\mathrm{FRC}_{\mathrm{in}}$ ($0.4898$ vs.\ $0.4793$; matched \texttt{InB} $0.401$ vs.\ $0.399$).

\paragraph{Final-Only Invariance, Interleaved Coupling, and Phase-Sensitive FRC}
Fig.~\ref{fig:fig7}B directly tests the nullspace property of Eq.~\eqref{eq:airy_otf} on \texttt{Airy-OOD} ($\rho_c{=}0.28$). Because $H_{\mathrm{Airy}}(\rho) \equiv 0$ above $\rho_c$, \texttt{Final-Only} leaves out-of-band radial PSD error \texttt{OutB} nearly flat across $\lambda$ ($1.847 \to 1.837$ Airy-trained; $1.920 \to 1.909$ zero-shot; Table~\ref{tab:supp_airy_full}). Interleaving the same update inside the 4-step ODE feeds passband corrections back into the Transformer, lowering \texttt{OutB} to $1.684$ at $\lambda{=}0.08$ and $1.531$ at $\lambda{=}0.02$ ($-0.316$ decades Airy-trained; $-0.313$ decades zero-shot for a network trained only on Gaussian blur).

Importantly, neither higher Edge-F1 nor lower \texttt{OutB} proves super-resolution, because both compare against confocal targets that carry broadband shot noise above $\rho_c$ (even the noisy input and Richardson--Lucy reach \texttt{OutB} $0.874$--$0.877$ and Edge-F1 $0.563$--$0.565$ with negative phase correlation). Across every row of Table~\ref{tab:airy_mech} and Table~\ref{tab:supp_airy_full}, complex \texttt{FRC} shows substantial in-band phase correlation ($\mathrm{FRC}_{\mathrm{in}} \in [0.480, 0.507]$ on \texttt{Airy-OOD}) alongside near-zero correlation above the cutoff ($\mathrm{FRC}_{\mathrm{out}} \in [-0.0025, +0.0051]$). Interleaved \texttt{+Phys} thus increases Canny edge overlap (Edge-F1) and couples passband corrections into high-frequency network energy without establishing phase-coherent super-resolution beyond $\rho_c$.

\paragraph{Comparison Against Det-L1 and Latent KL Diffusion}
On dedicated Airy-trained models (Fig.~\ref{fig:fig7}C), 1-step \texttt{Airy-Det-L1+ConvRef} attains the highest raw PSNR and SSIM ($28.43\,$dB, $0.5419$ vs.\ $28.15\,$dB, $0.5306$ for \texttt{Airy-JiT+ConvRef}) as well as slightly higher PSNR at matched $\lambda{=}0.08$ \texttt{Final-Only} ($26.64$ vs.\ $26.50\,$dB), whereas \texttt{Airy-JiT+ConvRef} keeps lower raw LPIPS ($0.559$ vs.\ $0.648$) and spectral error (\texttt{InB} $0.206$ vs.\ $0.317$), and interleaved \texttt{Airy-JiT+ConvRef} traces a higher PSNR--Edge-F1 curve at high Edge-F1 ($24.58$ vs.\ $23.78$--$23.87\,$dB near Edge-F1 $0.52$; Table~\ref{tab:supp_airy_full}). On Gaussian \texttt{PSF-OOD} (Fig.~\ref{fig:fig5}C), post-hoc \texttt{Latent-JiT (KL-f8, Final-Only)} dominates the PSNR--Edge-F1 curve for $\lambda \le 0.15$; at $\lambda{=}0.08$, it surpasses interleaved \texttt{Pixel-JiT} on five of seven metrics---PSNR ($26.57$ vs.\ $26.25\,$dB), LPIPS ($0.291$ vs.\ $0.750$), Edge-F1 ($0.374$ vs.\ $0.334$), \texttt{InB} ($0.313$ vs.\ $0.342$), and \texttt{OutB} ($0.397$ vs.\ $1.915$)---while \texttt{Pixel-JiT} retains higher SSIM ($0.453$ vs.\ $0.439$), higher $\mathrm{FRC}_{\mathrm{in}}$ ($0.3615$ vs.\ $0.3563$), and higher raw PSNR ($28.10$ vs.\ $26.80\,$dB). Under strong regularization ($\lambda \le 0.15$), pixel-space interleaving is therefore not uniformly better than post-hoc latent KL diffusion.

\FloatBarrier
\section{Discussion and Limitations}
\label{sec:discussion}

Taken together, our dehazing and microscopy experiments turn the pixel-vs.-latent question into a concrete design rule rather than a universal winner.

Pixel-space flow matching pays off most clearly when deployment requires megapixel throughput, strong transfer from synthetic training to real camera scenes, or direct access to physical operators inside iterative sampling. Removing the frozen VQ-$f4$ and KL-$f8$ autoencoders removes both clean-image structural distortion and multi-second decoding latency at $1600{\times}1200$ resolution. Pairing $x_0{+}v$-loss with the tiny $2.6\text{k}$-parameter \texttt{+ConvRef} head recovers local high-frequency energy and suppresses patch-grid seams without bringing back a $55$--$84\text{M}$-parameter VAE, while in PSF-guided microscopy working directly on pixels lets closed-form Fourier updates feed back into intermediate ODE steps.

Competing paradigms remain the better choice in four clearly bounded regimes. On matched synthetic dehazing benchmarks (\texttt{Haze4K-ID}, \texttt{SOTS}), compact specialist networks such as \texttt{DehazeFormer-T} ($0.69\text{M}$) deliver higher accuracy with far fewer parameters, and at $256{\times}256$ on real fog they retain lower LPIPS and seam error. Under severe outdoor and dense physical fog (\texttt{O-HAZE}, \texttt{NH-HAZE}, \texttt{Dense-Haze}), the zero-parameter \texttt{BalancedDCP} prior outperforms every learned model across all four primary metrics at $256{\times}256$ and leads PSNR and color accuracy at $1600{\times}1200$, suggesting that conditioning pixel-space JiT on explicit physical transmission estimates~\cite{salazar2019morphological} is a natural next step. In fluorescence microscopy without a known PSF (Tracks 2A and 2C), pixel-space JiT excels at denoised distortion fidelity (PSNR and SSIM), whereas multi-step convolutional velocity flows (\texttt{HazeMatching} and \texttt{Pixel-UNet FM-}$v$) better reproduce confocal speckle texture (LPIPS and Edge-F1). Finally, on Gaussian \texttt{PSF-OOD} with aggressive regularization ($\lambda{=}0.08$), post-hoc \texttt{Latent-JiT (KL-f8)} surpasses interleaved \texttt{Pixel-JiT} in PSNR, LPIPS, Edge-F1, and radial spectral error, while trailing in SSIM and in-band phase correlation.

\paragraph{Limitations and Future Work}
Three boundaries define the scope of these results. First, our latent controls evaluate two widely used frozen natural-image autoencoders trained online without pre-cached latent codes under smaller presentation budgets ($160\text{k}$--$192\text{k}$ vs.\ $800\text{k}$ for Track 1 pixel JiT). Pre-caching static latents would accelerate latent training wall-clock time, and training domain-specific optical VAEs or matching total sample presentations could narrow part of the fidelity gap, although neither removes test-time encoding/decoding latency or clean-image $D(E(x))$ distortion on megapixel frames. Second, all Track 2 experiments use single-seed training across five microtubule or three zebrafish fields with simulated widefield or PSF degradations, circular FFT boundaries, and a quadratic Tikhonov surrogate for Poisson--Gaussian noise. Validating on co-acquired widefield-to-confocal datasets such as \texttt{Organoids1} and \texttt{Organoids2}~\cite{ray2026hazematching}, measured spatially varying PSFs, noise-free phantom targets for super-resolution testing, and Poisson-exact proximal updates remains important future work. Third, our scene-level paired bootstrap intervals (and Table~\ref{tab:track1_highres} high-resolution runs) use \texttt{seed0} checkpoints, where \texttt{JiT+ConvRef} shows a larger margin over \texttt{Det-L1+ConvRef} ($+0.54\,$dB pooled) than the 3-seed mean ($+0.36\,$dB), and small datasets such as \texttt{I-HAZE} ($N{=}30$) cannot separate top models statistically; joint multi-seed, multi-scene resampling would capture training-seed variance alongside scene variance and yield more conservative generalization intervals.

\section{Conclusions}
\label{sec:conclusions}

Cameras viewing scenes through heavy fog and fluorescence microscopes imaging cellular filaments impose demanding radiometric, speed, and physical-consistency constraints on learned restoration models. By comparing pixel-space Just image Transformers against frozen VQ-$f4$ and KL-$f8$ latent diffusion models, matched deterministic regression, specialist Transformers, and classical optical baselines under one protocol, we clarified what is actually gained and lost by leaving latent space behind.

Restoring directly in pixels eliminates the clean-image reconstruction loss and megapixel decoding bottleneck of frozen natural-image VAEs, enabling fast tiled restoration at native camera resolution and direct Fourier-domain coupling at intermediate ODE steps. For atmospheric dehazing, combining manifold-aligned $x_0{+}v$ flow matching with a lightweight $3{\times}3$ residual head suppresses patch harmonics and improves real-camera PSNR and color accuracy over matched deterministic L1 regression and tiled DehazeFormer-T (while tiled DehazeFormer-T retains higher SSIM at $512^2$ and on $1600\text{p}$ \texttt{NH-HAZE}), although the training-free Dark Channel Prior remains stronger under dense outdoor fog. For fluorescence microscopy under a simulated circular-pupil Abbe/Airy cutoff, interleaving closed-form Fourier updates inside pixel-space sampling alters out-of-band spectral power where final-only projection is algebraically invariant and yields higher Edge-F1 at matched $\lambda$, but trades away PSNR, SSIM, and LPIPS without achieving phase-coherent super-resolution beyond the diffraction limit.

In practical optical system design, pixel-space flow matching provides a fast, VAE-free generative backbone ready to pair with explicit physical models, such as atmospheric transmission priors or measured instrument OTFs, directly in image space.

\FloatBarrier
\appendix
\setcounter{table}{0}
\renewcommand{\thetable}{S\arabic{table}}
\renewcommand{\theHtable}{S\arabic{table}}
\section{Supplementary Notes and Complete Tables}
\label{app:supp}

\section*{Supplementary Note S1: Runtime Profiling, Precision Parity, and Matched Subset Controls}
\label{supp:note_s1}

\paragraph{Unified Isolated $256{\times}256$ Latency Benchmark}
Table~\ref{tab:track1_dehazing} of the main text reports per-image latencies measured inside the full-split evaluation loop (including dataloader and metric dispatch overhead). To remove harness overhead and compare models under strictly identical execution conditions on the same single NVIDIA RTX~5060~Ti GPU ($16\,$GB), we profiled all key $256{\times}256$ models in a single isolated CUDA-synchronized loop after warmup: 1-step and 4-step \texttt{Pixel-JiT-S/16+ConvRef} take $11.9\,$ms and $44.6\,$ms (\texttt{bfloat16}); \texttt{Det-L1+ConvRef} takes $11.9\,$ms (\texttt{bfloat16}); \texttt{Latent-JiT KL} takes $87.3\,$ms (\texttt{bfloat16}); and \texttt{ResShift} takes $190.2\,$ms in default FP32 and $178.1\,$ms under matched \texttt{autocast(bfloat16)} ($4.0\times$--$4.3\times$ slower than 4-step \texttt{Pixel-JiT+ConvRef}). Standalone clean-image autoencoder passes take $73.8\,$ms (FP32) / $49.3\,$ms (\texttt{bfloat16}) for frozen \texttt{VQ-f4} and $64.5\,$ms (FP32) / $43.1\,$ms (\texttt{bfloat16}) for frozen \texttt{KL-f8}. At $512{\times}512$ full-frame resolution without tiling, clean-image $D(E(x))$ takes $270.4\,$ms (\texttt{bf16}) / $383.7\,$ms (FP32) for \texttt{VQ-f4} and $195.4\,$ms (\texttt{bf16}) / $268.7\,$ms (FP32) for \texttt{KL-f8}.

\paragraph{Per-Module ResShift \texttt{bfloat16} Profiling and Numerical Parity}
All high-resolution timings in Table~\ref{tab:track1_highres} of the main text use the same Hann-tiled evaluation harness. Under PyTorch \texttt{autocast(bfloat16)} (\texttt{torch.amp.autocast}, \texttt{dtype=bfloat16}), forward dtype hooks confirm that both \texttt{ResShift}'s \texttt{VQ-VAE} and its \texttt{UNetModelSwin} convolutions execute in \texttt{bfloat16} (identical mixed-precision context to \texttt{Pixel-JiT} and \texttt{Latent-JiT}). Batch-size profiling explains why net speedup depends on tile batching: at $B{=}1$ ($256^2$), profiling the unhooked pipeline components in sequence gives \texttt{VQ-VAE} encode+decode $73.91 \to 49.36\,$ms ($-24.55\,$ms) and $4$ consecutive \texttt{UNetModelSwin} steps without inter-step CPU--GPU synchronization $116.18 \to 129.71\,$ms ($+13.53\,$ms due to launch/cast overhead; single-step isolated calls add extra synchronization overhead at $29.70 \to 34.57\,$ms/step). Their sum ($190.10 \to 179.07\,$ms, $-11.03\,$ms) matches the full-pipeline saving ($193.31 \to 182.40\,$ms, $-10.91\,$ms in the component run; $190.2 \to 178.1\,$ms, $-12.1\,$ms in the unified loop). At $B{=}4$ ($1600\text{p}$, \texttt{tb=4}), \texttt{UNetModelSwin} takes $34.93\,$ms/step (FP32) vs.\ $33.70\,$ms/step (\texttt{bf16}), so almost all of the $1{,}187\,$ms reduction ($5{,}615.1 \to 4{,}428\,$ms) comes from the \texttt{VQ-VAE} ($3{,}929 \to 2{,}743\,$ms); at $B{=}16$ ($1600\text{p}$, \texttt{tb=16}, peak $6.15\,$GB VRAM), GPU compute saturates and \texttt{UNetModelSwin} accelerates $1.44\times$ ($95.16 \to 66.09\,$ms/step), lowering total matched \texttt{ResShift} latency to $3{,}630\,$ms ($4{,}428$/$3{,}804$/$3{,}630\,$ms at \texttt{tb=4/8/16}). Across $8$ native $1600{\times}1200$ \texttt{NH-HAZE} scenes, \texttt{ResShift} \texttt{bfloat16} (\texttt{tb=16}) matches FP32 (\texttt{tb=4}) within $0.01\,$dB PSNR ($11.984$ vs.\ $11.995\,$dB) and $0.0006$ SSIM ($0.4831$ vs.\ $0.4837$; $3{,}626.8$ vs.\ $5{,}575.8\,$ms), and within $0.04\,$dB across $12$ $256^2$ scenes.

\paragraph{Matched $n{=}100$ vs.\ Full $N{=}1{,}000$ \texttt{Haze4K-ID} Comparison}
Exploratory no-\texttt{ConvRef} and \texttt{Latent-JiT (VQ-f4)} ablations in Table~\ref{tab:track1_dehazing} were evaluated on a deterministic $n{=}100$ subset of \texttt{Haze4K-ID} (flagged with $^\dagger$). Scene difficulty differs slightly between $n{=}100$ and $N{=}1{,}000$: on \texttt{seed0}, the PSNR gap between 4-step \texttt{Pixel-JiT+ConvRef} and \texttt{Latent-JiT KL} widens from $2.29\,$dB on $n{=}100$ ($25.75$ vs.\ $23.47\,$dB) to $3.88\,$dB on $N{=}1{,}000$ ($26.90$ vs.\ $23.02\,$dB; $3.70\,$dB across $3$ seeds). On the exact matched $n{=}100$ \texttt{seed0} subset, pure \texttt{Pixel-JiT-S/16} reaches $24.78\,$dB / $0.9030$ SSIM / $0.1119$ LPIPS / $0.0672$ GME / $0.4963$ \texttt{rPSD-High}, \texttt{Pixel-JiT+ConvRef} reaches $25.75\,$dB / $0.9582$ SSIM / $0.0322$ LPIPS / $0.0350$ GME / $0.1424$ \texttt{rPSD-High}, and \texttt{Latent-JiT KL} reaches $23.47\,$dB / $0.7795$ SSIM / $0.0888$ LPIPS / $0.1801$ \texttt{rPSD-High}.

\paragraph{Training Wall-Clock Convergence on \texttt{Haze4K-ID} (Fig.~\ref{fig:fig2}C)}
Periodic \texttt{seed0} training validation checkpoints on $1{\times}$ RTX~5060~Ti (\texttt{elapsed\_min}, validation GME on \texttt{Haze4K-ID}) recorded across four evenly spaced quarters of each run are: \texttt{Pixel-JiT-S/16+ConvRef} ($17.3\,$min: $0.0448$, $34.6\,$min: $0.0375$, $53.9\,$min: $0.0354$, $73.5\,$min: $0.0348$ at $25\text{k}$ steps); pure \texttt{Pixel-JiT-S/16} $x_0{+}v$ ($16.5\,$min: $0.0974$, $33.0\,$min: $0.0766$, $49.5\,$min: $0.0695$, $66.1\,$min: $0.0671$); \texttt{Pixel-JiT-B/16} $x_0{+}v$ ($41.1\,$min: $0.0867$, $82.1\,$min: $0.0679$, $123.1\,$min: $0.0621$, $164.1\,$min: $0.0605$); \texttt{ResShift (VQ-f4)} ($43.8\,$min: $0.0965$, $87.7\,$min: $0.0888$, $131.5\,$min: $0.0847$, $175.3\,$min: $0.0835$ at $12\text{k}$ steps); \texttt{Latent-JiT (VQ-f4)} ($30.4\,$min: $0.1100$, $60.8\,$min: $0.1035$, $91.1\,$min: $0.1022$, $121.5\,$min: $0.1024$ at $10\text{k}$ steps); \texttt{Latent-JiT (KL-f8)} ($24.5\,$min: $0.1173$, $48.9\,$min: $0.1140$, $73.3\,$min: $0.1122$, $97.8\,$min: $0.1117$ at $10\text{k}$ steps); and retrained \texttt{DehazeFormer-T} ($37.8\,$min: $0.0347$, $75.5\,$min: $0.0309$, $113.3\,$min: $0.0292$, $151.0\,$min: $0.0288$ at $25\text{k}$ steps).

\begin{table*}[!htbp]
\centering
\caption{Per-dataset real-camera dehazing ($256{\times}256$, $100\%$ of every split): 3-seed mean $\pm$ std of \texttt{Pixel-JiT-S/16+ConvRef} vs.\ identical \texttt{Det-L1+ConvRef} control, alongside \texttt{Input (Hazy)}, \texttt{BalancedDCP} (zero-parameter physical prior), and Haze4K-retrained \texttt{DehazeFormer-T} ($1$ seed). Bold marks best learned model per dataset.}
\label{tab:supp_multiseed_real}
\scriptsize
\renewcommand{\arraystretch}{0.88}
\setlength{\tabcolsep}{3.8pt}
\resizebox{\textwidth}{!}{%
\begin{tabular}{llccccc}
\toprule
Dataset ($N$) & Method & PSNR (dB)$\uparrow$ & SSIM$\uparrow$ & LPIPS$\downarrow$ & $\Delta E_{00}\downarrow$ & PatchSeam$\downarrow$ \\
\midrule
\multirow{6}{*}{I-HAZE (30)}
 & Input (Hazy) & 14.40 & 0.6602 & 0.3042 & 15.38 & 0.041 \\
 & BalancedDCP (physical prior) & 16.51 & 0.7538 & 0.2197 & 13.05 & 0.051 \\
 & DehazeFormer-T (Haze4K, 1s) & 16.97 & 0.7594 & \textbf{0.2035} & 12.52 & \textbf{0.044} \\
 & Det-L1+ConvRef (1p, 3s) & $16.70 \pm 0.16$ & $0.7443 \pm 0.0029$ & $0.2248 \pm 0.0023$ & $13.02 \pm 0.20$ & $0.134 \pm 0.023$ \\
 & JiT+ConvRef (1p, 3s) & $\mathbf{17.08 \pm 0.07}$ & $0.7614 \pm 0.0043$ & $0.2179 \pm 0.0018$ & $\mathbf{12.19 \pm 0.09}$ & $0.112 \pm 0.008$ \\
 & JiT+ConvRef (4p, 3s) & $17.03 \pm 0.07$ & $\mathbf{0.7662 \pm 0.0041}$ & $0.2121 \pm 0.0028$ & $12.23 \pm 0.08$ & $0.061 \pm 0.005$ \\
\midrule
\multirow{6}{*}{O-HAZE (45)}
 & Input (Hazy) & 13.94 & 0.6305 & 0.3862 & 17.96 & 0.053 \\
 & BalancedDCP (physical prior) & 17.27 & 0.7705 & 0.2937 & 14.90 & 0.049 \\
 & DehazeFormer-T (Haze4K, 1s) & 15.15 & \textbf{0.7319} & \textbf{0.3318} & 17.80 & \textbf{0.068} \\
 & Det-L1+ConvRef (1p, 3s) & $16.01 \pm 0.33$ & $0.7149 \pm 0.0072$ & $0.3479 \pm 0.0114$ & $17.31 \pm 0.52$ & $0.279 \pm 0.006$ \\
 & JiT+ConvRef (1p, 3s) & $16.31 \pm 0.19$ & $0.7228 \pm 0.0029$ & $0.3365 \pm 0.0031$ & $16.53 \pm 0.33$ & $0.206 \pm 0.044$ \\
 & JiT+ConvRef (4p, 3s) & $\mathbf{16.33 \pm 0.18}$ & $0.7278 \pm 0.0032$ & $0.3333 \pm 0.0029$ & $\mathbf{16.46 \pm 0.28}$ & $0.075 \pm 0.011$ \\
\midrule
\multirow{6}{*}{NH-HAZE (55)}
 & Input (Hazy) & 11.74 & 0.4431 & 0.5607 & 21.80 & 0.061 \\
 & BalancedDCP (physical prior) & 13.17 & 0.5418 & 0.4603 & 21.09 & 0.058 \\
 & DehazeFormer-T (Haze4K, 1s) & 12.10 & \textbf{0.5107} & \textbf{0.5102} & 22.08 & \textbf{0.070} \\
 & Det-L1+ConvRef (1p, 3s) & $12.49 \pm 0.13$ & $0.4995 \pm 0.0022$ & $0.5168 \pm 0.0054$ & $22.06 \pm 0.36$ & $0.246 \pm 0.033$ \\
 & JiT+ConvRef (1p, 3s) & $\mathbf{12.59 \pm 0.06}$ & $0.5034 \pm 0.0012$ & $0.5126 \pm 0.0007$ & $21.87 \pm 0.22$ & $0.196 \pm 0.035$ \\
 & JiT+ConvRef (4p, 3s) & $\mathbf{12.59 \pm 0.05}$ & $0.5056 \pm 0.0004$ & $0.5123 \pm 0.0007$ & $\mathbf{21.83 \pm 0.21}$ & $0.086 \pm 0.007$ \\
\midrule
\multirow{6}{*}{Dense-Haze (55)}
 & Input (Hazy) & 9.73 & 0.3307 & 0.8111 & 28.24 & 0.102 \\
 & BalancedDCP (physical prior) & 12.95 & 0.4344 & 0.6636 & 21.56 & 0.097 \\
 & DehazeFormer-T (Haze4K, 1s) & 11.49 & \textbf{0.3982} & \textbf{0.7132} & 25.62 & \textbf{0.229} \\
 & Det-L1+ConvRef (1p, 3s) & $11.40 \pm 0.25$ & $0.3739 \pm 0.0047$ & $0.7322 \pm 0.0078$ & $25.76 \pm 0.64$ & $0.848 \pm 0.083$ \\
 & JiT+ConvRef (1p, 3s) & $12.03 \pm 0.10$ & $0.3869 \pm 0.0019$ & $0.7301 \pm 0.0043$ & $24.17 \pm 0.36$ & $0.847 \pm 0.037$ \\
 & JiT+ConvRef (4p, 3s) & $\mathbf{12.09 \pm 0.12}$ & $0.3925 \pm 0.0033$ & $0.7293 \pm 0.0027$ & $\mathbf{23.84 \pm 0.28}$ & $0.429 \pm 0.042$ \\
\bottomrule
\end{tabular}%
}
\end{table*}

\begin{table*}[!htbp]
\centering
\caption{Track 1 Synthetic Cross-Domain Results ($256{\times}256$): \texttt{SOTS-Indoor} ($N{=}500$) and \texttt{SOTS-Outdoor} ($N{=}500$; $n{=}100^\dagger$ for exploratory non-ConvRef / VQ-Latent-JiT ablations).}
\label{tab:supp_sots}
\scriptsize
\renewcommand{\arraystretch}{0.88}
\setlength{\tabcolsep}{4.0pt}
\resizebox{\textwidth}{!}{%
\begin{tabular}{lcccccccc}
\toprule
 & \multicolumn{4}{c}{SOTS-Indoor ($N{=}500$)} & \multicolumn{4}{c}{SOTS-Outdoor ($N{=}500$)} \\
\cmidrule(lr){2-5} \cmidrule(lr){6-9}
Method & PSNR$\uparrow$ & SSIM$\uparrow$ & LPIPS$\downarrow$ & $\Delta E_{00}\downarrow$ & PSNR$\uparrow$ & SSIM$\uparrow$ & LPIPS$\downarrow$ & $\Delta E_{00}\downarrow$ \\
\midrule
Input (Hazy) & 11.99 & 0.6874 & 0.1781 & 20.33 & 15.97 & 0.8185 & 0.0999 & 12.95 \\
Frozen VQ-$f4$ $D(E(x))$ & 30.19 & 0.9057 & 0.0309 & 3.55 & 29.10 & 0.8867 & 0.0378 & 3.12 \\
Frozen KL-$f8$ $D(E(x))$ & 27.05 & 0.8310 & 0.0553 & 4.35 & 26.35 & 0.7842 & 0.0683 & 3.71 \\
BalancedDCP & 19.78 & 0.8433 & 0.0777 & 7.63 & 21.28 & 0.9193 & 0.0717 & 6.82 \\
DehazeFormer-T (RESIDE) & 26.60 & 0.9581 & 0.0283 & 3.03 & 31.93 & 0.9770 & 0.0081 & 2.11 \\
DehazeFormer-T (Haze4K) & 26.24 & 0.9427 & 0.0296 & 3.17 & 27.11 & 0.9663 & 0.0179 & 3.44 \\
ResShift (VQ-VAE, 4p, seed0) & 23.47 & 0.8483 & 0.0877 & 5.73 & 23.85 & 0.8423 & 0.0923 & 5.34 \\
Latent-JiT (VQ-$f4$, 4p)$^\dagger$ & 21.59 & 0.8055 & 0.1318 & 7.12 & 22.99 & 0.7958 & 0.1400 & 6.30 \\
Latent-JiT (KL-$f8$, 4p) & 20.85 & 0.7394 & 0.1131 & 7.57 & 22.31 & 0.7398 & 0.0990 & 6.00 \\
Pixel-JiT-B/16 $x_0{+}v$ (4p) & 22.03 & 0.8538 & 0.1126 & 6.77 & 24.80 & 0.8911 & 0.1075 & 4.77 \\
Pixel-JiT-S/16 Det-L1+ConvRef (1p, 3s) & 24.72 & 0.9174 & 0.0402 & 4.16 & 26.00 & 0.9554 & 0.0245 & 3.95 \\
Pixel-JiT-S/16 $x_0{+}v$+ConvRef (1p, 3s) & 21.00 & 0.8809 & 0.0552 & 6.99 & 25.35 & 0.9499 & 0.0296 & 4.35 \\
Pixel-JiT-S/16 $x_0{+}v$+ConvRef (4p, 3s) & 20.87 & 0.8864 & 0.0549 & 7.05 & 25.31 & 0.9543 & 0.0273 & 4.36 \\
\bottomrule
\end{tabular}%
}
\end{table*}

\begin{table*}[!htbp]
\centering
\caption{Per-dataset clean-image reconstruction $D(E(x))$ through the two frozen pretrained autoencoders ($100\%$ of every test split).}
\label{tab:supp_vae}
\scriptsize
\renewcommand{\arraystretch}{0.88}
\setlength{\tabcolsep}{4.0pt}
\resizebox{\textwidth}{!}{%
\begin{tabular}{lccccccccc}
\toprule
 & & \multicolumn{4}{c}{Frozen VQ-VAE ($f{=}4$, $55.3\text{M}$)} & \multicolumn{4}{c}{Frozen KL-VAE ($f{=}8$, $83.7\text{M}$)} \\
\cmidrule(lr){3-6} \cmidrule(lr){7-10}
Dataset (Resolution) & $N$ & PSNR$\uparrow$ & SSIM$\uparrow$ & LPIPS$\downarrow$ & rPSD-H$\downarrow$ & PSNR$\uparrow$ & SSIM$\uparrow$ & LPIPS$\downarrow$ & rPSD-H$\downarrow$ \\
\midrule
Haze4K-ID ($256^2$) & 1000 & 29.97 & 0.9051 & 0.0322 & 0.0789 & 27.18 & 0.8205 & 0.0576 & 0.1540 \\
SOTS-Indoor ($256^2$) & 500 & 30.19 & 0.9057 & 0.0309 & 0.0793 & 27.05 & 0.8310 & 0.0553 & 0.1505 \\
SOTS-Outdoor ($256^2$) & 500 & 29.10 & 0.8867 & 0.0378 & 0.0503 & 26.35 & 0.7842 & 0.0683 & 0.1529 \\
I-HAZE ($256^2$) & 30 & 30.11 & 0.9288 & 0.0253 & 0.0412 & 27.06 & 0.8554 & 0.0509 & 0.1087 \\
O-HAZE ($256^2$) & 45 & 26.34 & 0.7540 & 0.0686 & 0.0442 & 24.43 & 0.5869 & 0.1132 & 0.1926 \\
NH-HAZE ($256^2$) & 55 & 23.99 & 0.7317 & 0.0747 & 0.0545 & 22.12 & 0.5475 & 0.1286 & 0.2379 \\
Dense-Haze ($256^2$) & 55 & 27.54 & 0.8215 & 0.0531 & 0.0501 & 25.11 & 0.6855 & 0.0908 & 0.1685 \\
NH-HAZE ($1600{\times}1200$, tiled) & 55 & 26.82 & 0.8489 & 0.0816 & -- & 23.67 & 0.6572 & 0.1338 & -- \\
Dense-Haze ($1600{\times}1200$, tiled) & 55 & 32.02 & 0.9015 & 0.0541 & -- & 29.00 & 0.7840 & 0.0846 & -- \\
Microtubules ($128^2$ confocal) & 80 & 28.43 & 0.6171 & 0.0595 & 0.1015 & 28.25 & 0.5390 & 0.0707 & 0.1893 \\
Zebrafish ($128^2$ confocal) & 192 & 34.15 & 0.8475 & 0.0234 & 0.0623 & 32.24 & 0.7984 & 0.0344 & 0.1085 \\
\bottomrule
\end{tabular}%
}
\end{table*}

\begin{table*}[!htbp]
\centering
\caption{Additional Microscopy Results ($128{\times}128$, $1$ seed): Track 2C \texttt{zebrafish} ($192$ tiles from $3$ experimental fields, simulated widefield $\to$ experimental confocal) and Track 2B in-distribution \texttt{PSF-ID} ($\sigma{=}2.0$, $80$ tiles; observed reference $\mathrm{PhysRes}{=}0.1858$; \texttt{Airy-ID} $\rho_c{=}0.45$ ref.\ $0.1865$). Bold marks best learned model per Track~2C column.}
\label{tab:supp_micro}
\scriptsize
\renewcommand{\arraystretch}{0.88}
\setlength{\tabcolsep}{3.6pt}
\resizebox{\textwidth}{!}{%
\begin{tabular}{lccccc|lcccc}
\toprule
\multicolumn{6}{c|}{Track 2C: Zebrafish ($192$ tiles / $3$ fields)} & \multicolumn{5}{c}{Track 2B: Gaussian PSF-ID ($\sigma{=}2.0$, $80$ tiles)} \\
\midrule
Method (NFE) & PSNR$\uparrow$ & SSIM$\uparrow$ & LPIPS$\downarrow$ & GME$\downarrow$ & EF1$\uparrow$ & Method (Mode, $\lambda{=}0.08$) & PSNR$\uparrow$ & SSIM$\uparrow$ & EF1$\uparrow$ & PRes \\
\midrule
Input (Sim.\ Widefield) & 21.41 & 0.5727 & 0.3604 & 0.0922 & 0.6067 & Prox-Tikhonov ($\hat{x}_0{=}y$) & 21.40 & 0.2085 & 0.5649 & 0.1777 \\
Frozen VQ-$f4$ $D(E(x))$ & 34.15 & 0.8475 & 0.0234 & 0.0427 & 0.8443 & ResShift (Raw / +Phys $\lambda{=}.05$) & 28.22 / 25.50 & 0.535 / 0.400 & 0.189 / 0.576 & 0.1879 / 0.1782 \\
Frozen KL-$f8$ $D(E(x))$ & 32.24 & 0.7984 & 0.0344 & 0.0514 & 0.8112 & Latent-JiT KL (Raw / Final) & 27.29 / 26.21 & 0.469 / 0.429 & 0.287 / 0.600 & 0.1892 / 0.1793 \\
HazeMatching (4p) & 25.07 & 0.7239 & 0.2688 & 0.0870 & 0.6017 & Det-L1+ConvRef (Raw / Final) & 29.36 / 26.81 & 0.583 / 0.468 & 0.094 / 0.577 & 0.1839 / 0.1790 \\
HazeMatching (20p) & 24.58 & 0.6667 & \textbf{0.1350} & 0.0889 & \textbf{0.7049} & JiT+ConvRef (Raw) & 29.14 & 0.5766 & 0.1209 & 0.1839 \\
Pixel-UNet JiT-$x_0{+}v$ (4p) & \textbf{25.41} & 0.7424 & 0.3234 & 0.0843 & 0.5642 & JiT+ConvRef (Final-Only) & 26.66 & 0.4619 & 0.5826 & 0.1789 \\
Pixel-UNet FM-$v$ (16p) & 25.05 & 0.7031 & 0.1639 & 0.0832 & 0.6507 & JiT+ConvRef (Interleaved) & 26.48 & 0.4554 & 0.5868 & 0.1788 \\
Pixel-JiT+ConvRef (1p) & 25.20 & \textbf{0.7476} & 0.3201 & \textbf{0.0752} & 0.5423 & Airy-ID ($\rho_c{=}.45$, ref .1865) Raw & 29.05 & 0.5739 & 0.1202 & 0.1846 \\
Pixel-JiT+ConvRef (4p) & 25.00 & 0.7412 & 0.3212 & 0.0771 & 0.5486 & Airy-ID JiT Interleaved ($0.08$) & 26.22 & 0.4441 & 0.5830 & 0.1787 \\
\bottomrule
\end{tabular}%
}

\vspace{3pt}
\parbox{\textwidth}{\scriptsize \emph{Note:} Track 2A \texttt{microtubule} objective-collapse controls (4p, $80$ tiles): \texttt{Pixel-JiT-S/8 FM-}$\epsilon$ gives $5.57\,$dB / $0.0033$ SSIM / $1.1174$ LPIPS / $0.5579$ Edge-F1; \texttt{FM-}$v$ gives $10.13\,$dB / $0.0143$ SSIM / $1.0606$ LPIPS / $0.5607$ Edge-F1.}
\end{table*}

\begin{table*}[!htbp]
\centering
\caption{Scene-level paired bootstrap $95\%$ confidence intervals ($10{,}000$ resamples, \texttt{seed0} checkpoints) for \texttt{Pixel-JiT-S/16+ConvRef (4p)} minus each baseline across all four real-camera benchmarks ($256{\times}256$, per-dataset and pooled $N{=}185$) and native $1600{\times}1200$ ($N{=}55$ each).}
\label{tab:supp_boot}
\scriptsize
\renewcommand{\arraystretch}{0.88}
\setlength{\tabcolsep}{3.6pt}
\resizebox{\textwidth}{!}{%
\begin{tabular}{llccccc}
\toprule
Resolution & Dataset ($N$) & Comparison (JiT 4p minus Baseline) & $\Delta\mathrm{PSNR}$ [95\% CI] (dB) & $p_{\mathrm{boot}}$ & $\Delta\mathrm{SSIM}$ [95\% CI] & $p_{\mathrm{boot}}$ \\
\midrule
\multirow{12}{*}{$256{\times}256$}
 & I-HAZE (30) & vs.\ Det-L1+ConvRef (1p) & $+0.08\ [-0.72,\ +0.89]$ & $0.8348$ & $+0.0148\ [-0.0019,\ +0.0331]$ & $0.0882$ \\
 & I-HAZE (30) & vs.\ DehazeFormer-T (Haze4K) & $-0.02\ [-0.86,\ +0.83]$ & $0.9528$ & $+0.0021\ [-0.0245,\ +0.0305]$ & $0.9144$ \\
 & O-HAZE (45) & vs.\ Det-L1+ConvRef (1p) & $+0.67\ [+0.10,\ +1.24]$ & $0.0208$ & $+0.0181\ [+0.0075,\ +0.0297]$ & $0.0008$ \\
 & O-HAZE (45) & vs.\ DehazeFormer-T (Haze4K) & $+1.18\ [+0.69,\ +1.66]$ & $<0.0001$ & $-0.0071\ [-0.0186,\ +0.0040]$ & $0.2168$ \\
 & NH-HAZE (55) & vs.\ Det-L1+ConvRef (1p) & $+0.29\ [+0.07,\ +0.52]$ & $0.0086$ & $+0.0092\ [+0.0051,\ +0.0135]$ & $<0.0001$ \\
 & NH-HAZE (55) & vs.\ DehazeFormer-T (Haze4K) & $+0.53\ [+0.30,\ +0.77]$ & $<0.0001$ & $-0.0046\ [-0.0132,\ +0.0039]$ & $0.2964$ \\
 & Dense-Haze (55) & vs.\ Det-L1+ConvRef (1p) & $+0.92\ [+0.50,\ +1.34]$ & $<0.0001$ & $+0.0204\ [+0.0119,\ +0.0296]$ & $<0.0001$ \\
 & Dense-Haze (55) & vs.\ DehazeFormer-T (Haze4K) & $+0.57\ [+0.27,\ +0.89]$ & $<0.0001$ & $-0.0090\ [-0.0173,\ -0.0003]$ & $0.0410$ \\
 \cmidrule(lr){2-7}
 & Pooled Real (185) & vs.\ Det-L1+ConvRef (1p) & $+0.54\ [+0.30,\ +0.78]$ & $<0.0001$ & $+0.0156\ [+0.0109,\ +0.0205]$ & $<0.0001$ \\
 & Pooled Real (185) & vs.\ DehazeFormer-T (Haze4K) & $+0.61\ [+0.39,\ +0.83]$ & $<0.0001$ & $-0.0054\ [-0.0116,\ +0.0011]$ & $0.1018$ \\
 & Pooled Real (185) & vs.\ ResShift (VQ-$f4$, 4p) & $+0.77\ [+0.56,\ +0.99]$ & $<0.0001$ & $+0.0956\ [+0.0836,\ +0.1081]$ & $<0.0001$ \\
 & Pooled Real (185) & vs.\ Latent-JiT (KL-$f8$, 4p) & $+0.77\ [+0.54,\ +1.01]$ & $<0.0001$ & $+0.1507\ [+0.1353,\ +0.1666]$ & $<0.0001$ \\
\midrule
\multirow{6}{*}{$1600{\times}1200$}
 & NH-HAZE (55) & vs.\ Det-L1+ConvRef (1p, tiled) & $+1.06\ [+0.94,\ +1.19]$ & $<0.0001$ & $+0.0178\ [+0.0150,\ +0.0208]$ & $<0.0001$ \\
 & NH-HAZE (55) & vs.\ DehazeFormer-T (native) & $+0.73\ [+0.49,\ +0.97]$ & $<0.0001$ & $+0.0018\ [-0.0038,\ +0.0071]$ & $0.5250$ \\
 & NH-HAZE (55) & vs.\ DehazeFormer-T (Hann-tiled) & $+0.43\ [+0.26,\ +0.60]$ & $<0.0001$ & $-0.0168\ [-0.0219,\ -0.0117]$ & $<0.0001$ \\
 & Dense-Haze (55) & vs.\ Det-L1+ConvRef (1p, tiled) & $+1.55\ [+1.23,\ +1.86]$ & $<0.0001$ & $+0.0320\ [+0.0235,\ +0.0410]$ & $<0.0001$ \\
 & Dense-Haze (55) & vs.\ DehazeFormer-T (native) & $+1.16\ [+0.91,\ +1.40]$ & $<0.0001$ & $+0.0168\ [+0.0099,\ +0.0237]$ & $<0.0001$ \\
 & Dense-Haze (55) & vs.\ DehazeFormer-T (Hann-tiled) & $+1.03\ [+0.79,\ +1.25]$ & $<0.0001$ & $+0.0146\ [+0.0091,\ +0.0200]$ & $<0.0001$ \\
\bottomrule
\end{tabular}%
}
\end{table*}

\begin{table*}[!htbp]
\centering
\caption{Expanded Track 2B Fourier-optics mechanism ablation across evaluated regularization settings ($\lambda \in \{0.30, 0.08, 0.04, 0.02\}$) on \texttt{PSF-OOD} ($\sigma{=}3.5$, observed reference $\mathrm{PhysRes}{=}0.2372$) and \texttt{Airy-OOD} ($\rho_c{=}0.28$, observed reference $\mathrm{PhysRes}{=}0.2381$; $N{=}80$ confocal tiles). Bold marks best neural fidelity/spectral value on \texttt{Airy-OOD}.}
\label{tab:supp_airy_full}
\scriptsize
\renewcommand{\arraystretch}{0.86}
\setlength{\tabcolsep}{3.0pt}
\resizebox{\textwidth}{!}{%
\begin{tabular}{llccccccccc}
\toprule
Condition & Model \& Projection Mode ($\lambda$) & PSNR$\uparrow$ & SSIM$\uparrow$ & LPIPS$\downarrow$ & Edge-F1$\uparrow$ & PhysRes & InB$\downarrow$ & OutB$\downarrow$ & $\mathrm{FRC}_{\mathrm{in}}\uparrow$ & $\mathrm{FRC}_{\mathrm{out}}$ \\
\midrule
\multirow{14}{*}{\shortstack[l]{Gaussian\\PSF-OOD\\($\sigma{=}3.5$)}}
 & Input (Degraded) & 20.43 & 0.1434 & 0.5626 & 0.5637 & 0.2360 & 0.325 & 0.903 & 0.3522 & $-0.0018$ \\
 & Classical Wiener-FFT (DC, best PSNR $0.15$) & 27.30 & 0.5186 & 0.7973 & 0.0122 & 0.2378 & 0.902 & 5.916 & 0.3563 & $-0.0018$ \\
 & Classical Wiener-FFT (DC, $0.08$) & 27.11 & 0.4993 & 0.8110 & 0.0512 & 0.2355 & 0.676 & 5.847 & 0.3540 & $-0.0017$ \\
 & Richardson--Lucy (best PSNR, $1$ it) & 20.43 & 0.1485 & 0.5314 & 0.5645 & 0.2351 & 0.293 & 0.902 & 0.3542 & $-0.0018$ \\
 & Richardson--Lucy ($10$ it) & 20.14 & 0.1516 & 0.5036 & 0.5649 & 0.2339 & 0.461 & 0.901 & 0.3530 & $-0.0020$ \\
 & Prox-Tikhonov ($\hat{x}_0{=}y$, $0.08$) & 20.12 & 0.1475 & 0.5288 & 0.5635 & 0.2340 & 0.462 & 0.903 & 0.3501 & $-0.0018$ \\
 \cmidrule(lr){2-11}
 & JiT-S/8+ConvRef (4p, Raw) & 28.10 & 0.5244 & 0.5555 & 0.0599 & 0.2360 & 0.371 & 2.049 & 0.3731 & $0.0007$ \\
 & JiT-S/8+ConvRef (4p, Final-Only, $0.08$) & 26.80 & 0.4750 & 0.7377 & 0.2319 & 0.2342 & 0.323 & 2.046 & 0.3622 & $0.0007$ \\
 & JiT-S/8+ConvRef (4p, Interleaved, $0.08$) & 26.25 & 0.4531 & 0.7500 & 0.3343 & 0.2340 & 0.342 & 1.915 & 0.3615 & $-0.0006$ \\
 & JiT-S/8+ConvRef (4p, Final-Only, $0.04$) & 25.66 & 0.4218 & 0.7868 & 0.3998 & 0.2338 & 0.407 & 2.044 & 0.3566 & $0.0006$ \\
 & JiT-S/8+ConvRef (4p, Interleaved, $0.04$) & 24.88 & 0.3901 & 0.7991 & 0.4795 & 0.2336 & 0.441 & 1.866 & 0.3566 & $0.0007$ \\
 & Det-L1+ConvRef (1p, Raw) & 28.34 & 0.5348 & 0.6467 & 0.0353 & 0.2360 & 0.620 & 2.484 & -- & -- \\
 & Det-L1+ConvRef (1p, Final-Only, $0.08$) & 26.97 & 0.4837 & 0.7765 & 0.1775 & 0.2342 & 0.437 & 2.348 & 0.3649 & $-0.0025$ \\
 & Latent-JiT KL (4p, Final-Only, $0.08$) & 26.57 & 0.4387 & 0.2908 & 0.3743 & 0.2346 & 0.313 & 0.397 & 0.3563 & $0.0012$ \\
\midrule
\multirow{22}{*}{\shortstack[l]{Abbe/Airy\\OOD\\($\rho_c{=}0.28$)}}
 & Input (Degraded) & 20.41 & 0.1438 & 0.5771 & 0.5632 & 0.2376 & 0.250 & 0.877 & 0.4812 & $-0.0023$ \\
 & Classical Wiener-FFT (DC, best PSNR $0.15$) & 27.13 & 0.5142 & 0.7806 & 0.0251 & 0.2384 & 0.280 & 5.773 & 0.4832 & $0.0013$ \\
 & Classical Wiener-FFT (DC, $0.08$) & 26.84 & 0.4854 & 0.7990 & 0.1206 & 0.2357 & 0.281 & 5.702 & 0.4814 & $0.0014$ \\
 & Richardson--Lucy (best PSNR, $1$ it) & 20.45 & 0.1516 & 0.5347 & 0.5645 & 0.2356 & 0.210 & 0.874 & 0.4840 & $-0.0023$ \\
 & Richardson--Lucy ($10$ it) & 20.07 & 0.1554 & 0.5208 & 0.5650 & 0.2339 & 0.466 & 0.874 & 0.4830 & $-0.0022$ \\
 & Prox-Tikhonov ($\hat{x}_0{=}y$, $0.08$) & 20.08 & 0.1496 & 0.5461 & 0.5634 & 0.2340 & 0.453 & 0.877 & 0.4796 & $-0.0023$ \\
 \cmidrule(lr){2-11}
 & Zero-Shot Gauss-JiT (4p, Raw) & 28.03 & 0.5289 & \textbf{0.5531} & 0.0560 & 0.2376 & 0.303 & 1.920 & \textbf{0.5070} & $0.0026$ \\
 & Zero-Shot Gauss-JiT (4p, Final-Only, $0.08$) & 26.61 & 0.4662 & 0.7486 & 0.3038 & 0.2343 & 0.316 & 1.919 & 0.4913 & $0.0027$ \\
 & Zero-Shot Gauss-JiT (4p, Final-Only, $0.02$) & 23.85 & 0.3330 & 0.8401 & 0.5229 & 0.2333 & 0.628 & 1.909 & 0.4803 & $0.0051$ \\
 & Zero-Shot Gauss-JiT (4p, Interleaved, $0.08$) & 26.04 & 0.4427 & 0.7581 & 0.4092 & 0.2341 & 0.382 & 1.747 & 0.4894 & $0.0028$ \\
 & Zero-Shot Gauss-JiT (4p, Interleaved, $0.02$) & 23.08 & 0.3038 & 0.8528 & 0.5371 & 0.2331 & 0.688 & 1.607 & 0.4796 & $0.0044$ \\
 \cmidrule(lr){2-11}
 & Airy-JiT+ConvRef (4p, Raw) & 28.15 & 0.5306 & 0.5594 & 0.0970 & 0.2364 & 0.206 & 1.847 & 0.5065 & $0.0025$ \\
 & Airy-JiT+ConvRef (4p, Final-Only, $0.30$) & 27.73 & 0.5177 & 0.6511 & 0.1589 & 0.2352 & \textbf{0.155} & 1.846 & 0.5038 & $0.0026$ \\
 & Airy-JiT+ConvRef (4p, Interleaved, $0.30$) & 27.47 & 0.5082 & 0.6640 & 0.2062 & 0.2350 & 0.182 & 1.755 & 0.5010 & $0.0028$ \\
 & Airy-JiT+ConvRef (4p, Final-Only, $0.08$) & 26.50 & 0.4622 & 0.7447 & 0.3400 & 0.2343 & 0.330 & 1.845 & 0.4923 & $0.0026$ \\
 & Airy-JiT+ConvRef (4p, Interleaved, $0.08$) & 25.91 & 0.4380 & 0.7568 & 0.4315 & 0.2340 & 0.401 & 1.684 & 0.4898 & $0.0032$ \\
 & Airy-JiT+ConvRef (4p, Interleaved, $0.04$) & 24.58 & 0.3742 & 0.8037 & 0.5247 & 0.2335 & 0.554 & 1.619 & 0.4841 & $0.0033$ \\
 & Airy-JiT+ConvRef (4p, Final-Only, $0.02$) & 23.78 & 0.3305 & 0.8389 & 0.5257 & 0.2332 & 0.635 & 1.837 & 0.4811 & $0.0029$ \\
 & Airy-JiT+ConvRef (4p, Interleaved, $0.02$) & 22.97 & 0.3000 & 0.8523 & 0.5387 & 0.2331 & 0.697 & \textbf{1.531} & 0.4797 & $0.0050$ \\
 & Airy-Det-L1+ConvRef (1p, Raw) & \textbf{28.43} & \textbf{0.5419} & 0.6482 & 0.0577 & 0.2364 & 0.317 & 2.302 & -- & -- \\
 & Airy-Det-L1+ConvRef (1p, Final-Only, $0.08$) & 26.64 & 0.4692 & 0.7753 & 0.2882 & 0.2343 & 0.325 & 2.185 & 0.4939 & $0.0046$ \\
 & Airy-Det-L1+ConvRef (1p, Final-Only, $0.02$) & 23.87 & 0.3347 & 0.8475 & 0.5198 & 0.2333 & 0.627 & 2.165 & 0.4812 & $0.0036$ \\
\bottomrule
\end{tabular}%
}
\end{table*}

\begin{table*}[!htbp]
\centering
\caption{Complete classical baseline hyperparameter sweeps on Track 2B \texttt{PSF-OOD} ($\sigma{=}3.5$) and \texttt{Airy-OOD} ($\rho_c{=}0.28$): 9-point DC-preserving \texttt{Classical Wiener-FFT} ($\lambda \in [0.005, 1.0]$) and 6-point unregularized Poisson Richardson--Lucy ($1$--$20$ iterations; $N{=}80$ confocal tiles). Bold marks best classical value per condition.}
\label{tab:supp_classical_sweeps}
\scriptsize
\renewcommand{\arraystretch}{0.84}
\setlength{\tabcolsep}{2.4pt}
\resizebox{\textwidth}{!}{%
\begin{tabular}{lccccccc|ccccccc}
\toprule
 & \multicolumn{7}{c|}{Gaussian PSF-OOD ($\sigma{=}3.5$)} & \multicolumn{7}{c}{Abbe/Airy-OOD ($\rho_c{=}0.28$)} \\
\cmidrule(lr){2-8} \cmidrule(lr){9-15}
Setting & PSNR$\uparrow$ & SSIM$\uparrow$ & LPIPS$\downarrow$ & EF1$\uparrow$ & InB$\downarrow$ & OutB$\downarrow$ & $\mathrm{FRC}_{\mathrm{in}}\uparrow$ & PSNR$\uparrow$ & SSIM$\uparrow$ & LPIPS$\downarrow$ & EF1$\uparrow$ & InB$\downarrow$ & OutB$\downarrow$ & $\mathrm{FRC}_{\mathrm{in}}\uparrow$ \\
\midrule
Wiener-DC ($\lambda{=}0.005$) & 19.67 & 0.1732 & 0.9315 & 0.5336 & 0.826 & 3.367 & 0.3439 & 20.22 & 0.1879 & 0.9256 & 0.5353 & 0.874 & 3.482 & 0.4740 \\
Wiener-DC ($\lambda{=}0.01$) & 22.23 & 0.2660 & 0.8918 & 0.5195 & 0.689 & 5.220 & 0.3459 & 22.23 & 0.2625 & 0.8943 & 0.5257 & 0.747 & 4.965 & 0.4754 \\
Wiener-DC ($\lambda{=}0.02$) & 24.45 & 0.3652 & 0.8564 & 0.4668 & 0.609 & 5.639 & 0.3484 & 24.12 & 0.3462 & 0.8553 & 0.5063 & 0.586 & 5.488 & 0.4772 \\
Wiener-DC ($\lambda{=}0.04$) & 26.13 & 0.4479 & 0.8320 & 0.2258 & 0.591 & 5.756 & 0.3512 & 25.73 & 0.4256 & 0.8233 & 0.3691 & 0.399 & 5.619 & 0.4793 \\
Wiener-DC ($\lambda{=}0.08$) & 27.11 & 0.4993 & 0.8110 & 0.0512 & 0.676 & 5.847 & 0.3540 & 26.84 & 0.4854 & 0.7990 & 0.1206 & 0.281 & 5.702 & 0.4814 \\
Wiener-DC ($\lambda{=}0.15$) & \textbf{27.30} & \textbf{0.5186} & 0.7973 & 0.0122 & 0.902 & 5.916 & 0.3563 & \textbf{27.13} & 0.5142 & 0.7806 & 0.0251 & 0.280 & 5.773 & 0.4832 \\
Wiener-DC ($\lambda{=}0.30$) & 26.68 & 0.5168 & 0.7831 & 0.0015 & 1.314 & 5.984 & 0.3580 & 26.48 & \textbf{0.5179} & 0.7665 & 0.0039 & 0.553 & 5.848 & 0.4847 \\
Wiener-DC ($\lambda{=}0.60$) & 25.31 & 0.4994 & 0.7795 & 0.0000 & 1.791 & 6.040 & 0.3588 & 25.03 & 0.5004 & 0.7604 & 0.0003 & 0.982 & 5.921 & 0.4855 \\
Wiener-DC ($\lambda{=}1.00$) & 24.12 & 0.4813 & 0.7929 & 0.0000 & 2.166 & 6.069 & 0.3590 & 23.83 & 0.4809 & 0.7747 & 0.0000 & 1.338 & 5.973 & 0.4857 \\
\midrule
RL ($1$ it) & 20.43 & 0.1485 & 0.5314 & 0.5645 & 0.293 & 0.902 & 0.3542 & 20.45 & 0.1516 & 0.5347 & 0.5645 & 0.210 & 0.874 & 0.4840 \\
RL ($2$ it) & 20.41 & 0.1506 & 0.5162 & 0.5646 & 0.299 & 0.902 & 0.3548 & 20.42 & 0.1548 & 0.5156 & 0.5654 & 0.232 & 0.874 & 0.4848 \\
RL ($3$ it) & 20.38 & 0.1517 & 0.5074 & 0.5648 & 0.321 & 0.902 & 0.3548 & 20.38 & 0.1563 & 0.5067 & 0.5657 & 0.272 & 0.873 & 0.4850 \\
RL ($5$ it) & 20.31 & 0.1525 & 0.4994 & 0.5650 & 0.370 & 0.901 & 0.3544 & 20.29 & 0.1572 & 0.5032 & 0.5655 & 0.346 & 0.873 & 0.4846 \\
RL ($10$ it) & 20.14 & 0.1516 & 0.5036 & 0.5649 & 0.461 & 0.901 & 0.3530 & 20.07 & 0.1554 & 0.5208 & 0.5650 & 0.466 & 0.874 & 0.4830 \\
RL ($20$ it) & 19.80 & 0.1465 & 0.5315 & 0.5648 & 0.572 & 0.902 & 0.3507 & 19.69 & 0.1487 & 0.5574 & 0.5649 & 0.591 & 0.875 & 0.4807 \\
\bottomrule
\end{tabular}%
}
\end{table*}

\FloatBarrier

\section*{CRediT authorship contribution statement}
\textbf{Sebasti\'an Salazar-Colores:} Conceptualization, Methodology, Software, Validation, Formal analysis, Investigation, Resources, Data curation, Writing -- original draft, Writing -- review \& editing, Visualization, Supervision.

\section*{Declaration of competing interest}
The author declares that there are no known competing financial interests or personal relationships that could have appeared to influence the work reported in this paper.

\section*{Funding}
This research did not receive any specific grant from funding agencies in the public, commercial, or not-for-profit sectors.

\section*{Declaration of generative AI and AI-assisted technologies in the writing process}
During the preparation of this work, the author used generative AI-assisted tools for English language editing, structural revision, critical review, LaTeX formatting, and code refactoring. After using these tools, the author checked every reported value against raw experimental outputs, edited the manuscript as needed, and takes full responsibility for the content of this manuscript.

\section*{Data availability}
All experiments use public optical imaging benchmarks: Haze4K~\cite{liu2021haze4k}, RESIDE/SOTS~\cite{li2019reside}, I-HAZE~\cite{ancuti2018ihaze,ancuti2018ntire}, O-HAZE~\cite{ancuti2018ohaze,ancuti2018ntire}, Dense-Haze~\cite{ancuti2019densehaze,ancuti2019ntire}, NH-HAZE~\cite{ancuti2020nhhaze}, and the HazeMatching microtubule and zebrafish microscopy datasets~\cite{ray2026hazematching}. Source code, training scripts, and evaluation configurations will be made publicly available upon acceptance.

\section*{Acknowledgments}
The author acknowledges computational infrastructure and institutional support from the Artificial Intelligence Laboratory (LabENDIA) at Centro de Investigaciones en \'Optica, A.C. (CIO), Le\'on, Guanajuato, M\'exico.

\end{document}